\documentclass[preprint,aps,prc,amsmath,amssymb,showpacs,showkeys,floatfix,nofootinbib]{revtex4-2}

\usepackage{graphicx}
\usepackage{float}
\usepackage{dcolumn}
\usepackage[export]{adjustbox}
\usepackage{soul}
\usepackage{bm}
\usepackage[flushleft]{threeparttable}
\usepackage{hyperref}
\hypersetup{
  colorlinks   = true, 
  urlcolor     = blue, 
  linkcolor    = blue, 
  citecolor   = red 
}

\usepackage{siunitx}
\usepackage{tablefootnote}

\usepackage{comment}

\begin{document}

\title{Features of $\alpha$ and $\beta$ decay heating rates and their role in the behavior of late-time kilonova curves}
\author{D. F. Hernandez Porras}
\email{df.hernandezp1@uniandes.edu.co}
\affiliation{Departamento de F\'isica, Universidad de Los Andes,
Carrera 1 No. 18 A - 10, Bogot\'a 111711, Colombia}
\author{N. G. Kelkar}
\email{nkelkar@uniandes.edu.co}
\affiliation{Departamento de F\'isica, Universidad de Los Andes,
Carrera 1 No. 18 A - 10, Bogot\'a 111711, Colombia}
\author{D. F. Rojas-Gamboa}
\email{df.rojas11@uniandes.edu.co}
\affiliation{Departamento de F\'isica, Universidad de Los Andes,
Carrera 1 No. 18 A - 10, Bogot\'a 111711, Colombia}
\author{R. V. Lobato}
\email{lobato@cbpf.br}
\affiliation{Centro Brasileiro de Pesquisas Físicas, Rua Dr. Xavier Sigaud, 150, Rio
de Janeiro, 22290-180, RJ, Brazil} 
\author{M. Nowakowski}
\email{marek.nowakowski@ictp-saifr.org}
\affiliation{ICTP South American Institute for Fundamental 
Research (ICTP-SAIFR)
IFT-UNESP, Rua Bento Teobaldo Ferraz 271, Bloco 2,
01140-070 S\~ao Paulo, SP, Brazil
\\
and\\
Departamento de Física, Universidade Federal de S\~ao Paulo,
Brazil Rua S\~ao Nicolau, 210
CEP: 09913-030 Centro - Diadema - S\~ao Paulo, Brazil
}
\author{O. L. Caballero}
\email{ocaballe@uoguelph.ca}
\affiliation{Department of Physics, University of Guelph, Guelph, ON N1G 2W1, Canada}

\begin{abstract}
Kilonovae, or the electromagnetic signals that emerge from the ejecta of black hole-neutron star (NS) or NS-NS mergers, are expected to be powered by nuclear decays, since the ejecta are promising sites for the nucleosynthesis of heavy, unstable elements. One of the earliest models for the luminosity curves of kilonovae is revisited here, incorporating modifications that include the implementation of a nuclear reaction network with 6757 nuclei and 78910 reaction rates where 1439 are $\alpha$ decays and 4861 are $\beta^{-}$ decays of which 938 and 4669 are relevant ranging from ($Z=50$, $A=102$) to ($Z=110$, $A=281$) and ($Z=0$, $A=1$) to ($Z=110$, $A=373$) respectively. Just 256 and 1041 are experimental $\alpha$ and $\beta^{-}$ decay rates, respectively, indicating a strong dependence of heating rates on theoretical decay rates. With the data complemented by theoretical rates for the cases where data are not available, it has been found that the heating rate, $\dot\varepsilon(t)$, shows deviations over time from the commonly assumed power-law behavior, $\dot\varepsilon(t)\propto t^{-x}$, where $x$ typically ranges between 1 and 1.4. Small fluctuations from the power-law behavior of $\dot{\varepsilon}(t)$ can lead to bumps in the luminosity curves at specific times. The latter can be related to the decays of a few nuclear species that contribute significantly at late times. 
Comparison of decay rates from empirical formulae and models, and the sensitivity of the heating rates and luminosity curves to these inputs, is presented. {Sensitivity of the heating rate results to trajectories with different initial 
thermodynamical conditions is tested with an ensemble of 120 trajectories.} 
\end{abstract}


\maketitle
\section{Introduction}\label{intro}
Among the different signals in multimessenger astrophysics, the kilonovae are of particular interest to nuclear physicists. {Kilonovae are luminous electromagnetic transients following the merger of two neutron stars (NS) or a black hole and a NS, and constitute one component of a broader electromagnetic counterpart that may also include gamma-ray bursts and other precursor or afterglow emission.} In addition to producing gravitational waves detectable by ground-based interferometers, compact object mergers are likely to emit a variety of electromagnetic signals. For example, on August 17, 2017, the Advanced LIGO and Advanced Virgo gravitational-wave detectors made their first observation \cite{abbott/2017a} of a binary neutron star merger (NSM) with the subsequent identification of the electromagnetic counterparts in the same location, which supported the identification of the event as a NSM. An approximately 100-second gravitational-wave signal, GW170817, was followed by a short gamma-ray burst (sGRB), GRB 170817A, and an optical transient named SSS17a/AT 2017gfo, both located in the host galaxy NGC 4993. The source of the signal was detected across the electromagnetic spectrum in the X-ray, ultraviolet, optical, infrared, and radio bands—over hours, days, and weeks. These observations supported the hypothesis that GW170817 was produced by the merger of two neutron stars, followed by a sGRB and a kilonova \cite{abbott/2017a, margutti/2021, smartt/2017}. Following this milestone event, another kilonova was observed in association with the gamma-ray burst GRB 230307A by the James Webb Space Telescope (JWST) \cite{levan/2023}. A multi-wavelength analysis \cite{yang/2024} of the JWST and Hubble Space Telescope data for the same gamma-ray burst confirmed that kilonovae are the cosmic sites for the production of heavy r-process elements. Short gamma-ray bursts usually originate from mergers, and the long ones are expected to follow core-collapse supernovae. An exceptionally bright gamma-ray burst, GRB 211211A, was classified as a hybrid event with an associated kilonova whose luminosity is approximately 10${}^{42}$ ergs/s \cite{troja/2022}. 

The expanding ejecta produced during neutron-star mergers are highly rich in neutron matter, making them promising sites for r-process nucleosynthesis and the production of heavy and unstable elements \cite{wanajo/2014}. The radioactive decay of these nuclei powers the kilonova (sometimes called macronova) light curves \cite{metzger/2017, metzger/2019a}. Since these events reach peak luminosities approximately 1000 times higher than those of typical novae, the term kilonova was introduced by the authors in \cite{metzger/2010}. The kilonova light curves at a given time depend critically on the distribution of the amount of energy released by the different decays, such as $\alpha$, $\beta$, $\gamma$, and fission at different time scales \cite{hotokezaka/2016}. Though $\beta$ decay dominates in general, {the relative importance of fission and $\alpha$ decay depends on the ejecta composition and time; both can contribute significantly at late times, particularly through isotopes such as $^{254}$Cf, $^{223}$Ra, and $^{225}$Ac} \cite{barnes/2016, wu/2019}. The relative importance of each decay mode depends not only on the decay rate and the amount of energy $\epsilon$ released in each decay but, more importantly, on the efficiency $f(t)$ by which that energy thermalizes \cite{kasen/2019, zhu/2021}. Estimates of the heating rates $\dot{\epsilon}(t)$ as a function of time, $t$, due to the various radioactive decays are mostly done through standard network codes and typically fitted to power laws $t^{-x}$, in time \cite{hotokezaka/2016, rosswog/2024}. Interestingly, the fitted values of $x$ are in close agreement with analytical estimates in one of the pioneering works in \cite{metzger/2010}. 

{Although several studies based on r-process network calculations, as well as analytical and semi-analytical treatments, have been reported \cite{gong/2024, peng/2024},} there remain loopholes in our understanding of the energy production in kilonovae. In this paper, we shall revisit one of the earliest kilonova models by Li and Paczy\'nski \cite{li/1998} and present a detailed analysis using all available data on the $\alpha$ and $\beta$ decay modes. We shall point out some interesting features in the effective heating rates, defined as $\dot{\varepsilon}(t)=f_\alpha(t) \dot{\epsilon_\alpha}(t)+f_{\beta^{-}}(t) \dot{\epsilon_{\beta{-}}}(t)$, at different time scales and present some highlights of their role in the luminosity curves at late times. In the next section, the Li-Paczy\'nski (LP) model is briefly reviewed with the new inputs for the energy rates. An expression for the luminosity at late times is derived within this model, and the luminosity at late times is shown to be proportional to the effective heating rate. Similarities of the LP model with some other recent models in the literature will be discussed in this section. In Section \ref{section_decayrates}, a detailed comparison of the theoretical models for $\alpha$ and $\beta$ decay rates with data and the decay rates provided by the JINA Reaclib database will be presented. In Section \ref{heatrates}, results for the effective heating rates for $\alpha$ and $\beta$ decay will be presented using the available data on all relevant nuclei. Specific nuclear species with the highest contributions to the effective heating rates will be identified for both decay modes. The species with leading contributions to the heating rates and some interesting cases of nuclei producing a cascade of energy will be discussed in Section \ref{rol_nucleai}, which presents the role of specific nuclear species.
{Section \ref{sensitivity_traj} presents calculations with an ensemble of 120 trajectories to study the sensitivity of the heating rates to different $\alpha$ and
$\beta^{-}$ decay prescriptions across a big sample of different initial thermodynamic conditions.} 
The manifestation of particular features of the $\alpha$ and $\beta$ decay heating rates will be discussed in Section \ref{lightcurves} by presenting the calculations for the $\alpha$ and $\beta^-$ decay contributions to the bolometric luminosity as a function of time. The contributions will be assessed by comparing data on the bolometric luminosity that may receive contributions from other decay modes too. In Section \ref{summary}, we summarize the findings of this work.  

\section{Analytical and semi-analytical models}\label{section_II}
Motivated by the observations of Type Ia supernovae by the High-Z Supernova Search team \cite{schmidt/1998}, Li and Paczy\'nski \cite{li/1998} developed a model for the energy generation and luminosity of optical transients, now known as kilonovae, which they proposed would most likely follow mergers of neutron stars or a black hole and a neutron star. In the decades that followed, numerous observations (see \cite{troja/2022} for a review), together with increasingly sophisticated numerical modelling \cite{kawaguchi/2018, kawaguchi/2020}, greatly advanced the understanding of the physical processes involved. However, the simple model of LP remains particularly useful in providing a physical insight into the mechanism of powering kilonovae. In this work, we revisit the LP model in detail and propose modifications to the heating rates and the calculation of the bolometric luminosity, thereby. For comparison with our results, we also briefly discuss the features of two more recent models from the literature \cite{villar/2017, waxman/2018}. We consider the model of \cite{villar/2017} due to the striking similarity of the luminosity formula with that of the LP model, while the model of \cite{waxman/2018} is chosen due to its simplicity in providing a physical insight into kilonova modelling.

\subsection{Modified Li-Paczy\'nski (MLP) model}\label{LPM}
LP begin by assuming that the envelope of the expanding ejecta is spherical, its mass, $M$, and expansion velocity, $v$, are constant, and the density that is uniform in space decreases with time $t$ as
\begin{equation}\label{rho}
    \rho=\frac{3M}{4\pi R^{3}}=\frac{3M}{4\pi v^{3}}t^{-3} \,.
\end{equation}
More realistic kilonova models include a dynamical, non-spherical ejecta in addition to the post-merger spherical one considered above. Radiative transfer simulations for kilonovae show that the difference in the ejecta properties would be imprinted in the differences in the peak brightness and time of peak of the kilonovae \cite{kawaguchi/2020}. {For anisotropic ejecta, the observed peak time and brightness also depend on the viewing angle \cite{kawaguchi/2020}. If the merger leaves a magnetized neutron-star remnant (magnetar), its wind can additionally drive shock-breakout (SBO) emission through the ejecta \cite{wu/2022}.}

The LP model further assumes that the internal energy of the ejecta is governed by photons. The radiation energy density, i.e., energy per unit volume $V$ of the ejecta, is given by
\begin{equation}
    U=a T^4 =\frac{4\sigma}{c}T^4\,,
    \label{U}
\end{equation}
where $\sigma$ is the constant from the Stefan-Boltzmann law. Taking $U = 3P$ for a photon gas, defining the entropy per unit mass $S = s/M$, the internal energy per unit volume, $U = u/V$, and using the first law of thermodynamics, $du = Tds - PdV$, it is easy to see that 
\begin{equation}\label{Tds1}
    TdS=\frac{4\pi v^3t^3}{3M}dU+\frac{4\pi v^3t^2}{M}\frac{4}{3}Udt\, .
\end{equation}
Using this equation and {the equation of energy conservation}, namely 
\begin{equation}
    T\frac{dS}{dt}=\dot\varepsilon(t)-\frac{L}{M} \, ,
\end{equation}
where $\dot{\varepsilon}(t)$ is the effective heat generation rate (per gram per second), $L$ is the luminosity, and assuming a constant opacity $\kappa$, LP obtained the differential equation describing the variation of internal energy as
\begin{equation}\label{diffeq}
    \frac{dU}{dt}+\left[\frac{4}{t}+\left(\frac{\pi vc}{\kappa M}\right)t\right]U=\left(\frac{3M}{4\pi v^{3}t^3}\right)\dot\varepsilon(t) \,.
\end{equation}

\subsubsection{Bolometric luminosity}
LP assumed the radiative flux could be approximated using the standard formula for blackbody radiation, with the effective temperature taken as the average value of $T$ at an optical depth $\kappa \rho R$, where the opacity $\kappa$ is assumed to be constant. The radiative flux is then given by
\begin{equation}\label{flux}
    F\equiv\sigma T_{eff}^{4}\approx\frac{\sigma T^4}{\kappa \rho R}\,,
\end{equation}
and the luminosity by
\begin{equation}\label{lumin1}
    L=4\pi R^2F\approx\left(\frac{4\pi^2v^4c}{3\kappa M}\right)Ut^4.
\end{equation}

By solving the differential equation (\ref{diffeq}) and using (\ref{lumin1}), the luminosity can be written as
\begin{equation}\label{lumin_t<tc} 
    L(t)= \left(\frac{2M}{t_{LP}^2}\right) \exp\left(-\frac{t^2}{t_{LP}^2}\right)\int_0^t t^{\prime} \exp\left(\frac{t^{\prime 2}}{t_{LP}^2}\right)\dot\varepsilon(t^{\prime})dt^{\prime}\, ,
\end{equation}
with $t_{LP} =\sqrt{(2 \kappa M) / (\pi v c)}$. Note that the formula (\ref{flux}) is valid only at early times when the optical depth ($\kappa \rho R$) is much greater than unity. Consequently, the solution is also limited to early times
of the order of 5-6 days, for example, for $\kappa$ = 0.2 (see the discussion of critical time below). Apart from that, an analytical expression for the effective heating rate, $\dot{\varepsilon}(t)$, would be required to solve the integral. Assuming a power-law or exponential behavior of the heating rate $\dot\epsilon(t)$, a thermalization $f(t)=1$, and given the relation $\dot{\varepsilon}(t) = \dot{\epsilon}(t) f(t)$, the luminosity can be calculated analytically \cite{li/1998}.

In the following subsection, the opacity problem in Eq. (\ref{flux}) will be discussed, and an alternative way to evaluate the luminosity at early and late times separately will be proposed by identifying a critical time at which this distinction is made. A method to evaluate $\dot{\varepsilon}(t)$ will also be proposed by performing a discrete sum over all available decays and using an analytical approximation for the thermalization. The LP model with these modifications shall be referred to as the modified LP model (MLP). This approach will be used to identify and predict the roles of certain critical elements and their impact on the light curve. 

\subsubsection{Optical depth problem}
One of the limitations of the differential equation derived by LP arises from the approximation used for the radiative flux in (\ref{flux}). As the ejecta expands and the density decreases, the diffusion-underlying approximation of this equation ceases to be valid once the optical depth becomes smaller than unity. This occurs when the time exceeds a critical time $t_c$, defined by $\tau=1$. Using equation (\ref{rho}), this critical time is given by
\begin{equation}\label{crittime}
    t_c=\sqrt{\frac{3\kappa M}{4\pi v^2}}=5.6d\left(\frac{\kappa}{0.2\:cm^2g^{-1}}\right)^{1/2}\left(\frac{M}{0.05M_{\odot}}\right)^{1/2}\left(\frac{v}{0.15c}\right)^{-1} .
\end{equation}
where $t_c$ has been written with $v = 0.15 c$ for the velocity of the ejecta, $M = 0.05 \,M_{\odot}$ its mass, and $\kappa = 0.2\, {\rm cm^2\, g^{-1}}$ which will be used eventually. At $t=t_c$, the ejecta {transition} from an optically thick to a marginally optically thin regime. For $t>t_c$, we approximate the emission using the blackbody form. Therefore, the flux would be 
\begin{equation}
    F(t)\approx \sigma T^4.
\end{equation}
Using $L = 4\pi R^2 \sigma T^4$ together with $U = aT^4 = (4\sigma/c)T^4$, one obtains $L = \pi c v^2 t^2 U$. 
As a result, the differential equation takes the following form at late times: 
\begin{equation}\label{diffeqlt}
    \frac{dU}{dt}+\left(4+\frac{3c}{4v}\right)\frac{U}{t}=\left(\frac{3M}{4\pi v^3}\right)\frac{\dot\varepsilon(t)}{t^3}.
\end{equation}
The main difference between equations (\ref{diffeq}) and (\ref{diffeqlt}) is the time dependence in the second term. Consequently, the solution given by equation (\ref{lumin_t<tc}) becomes
\begin{equation}
    L(t) = L(t_c) \left( \frac{t_c}{t} \right)^{2 + 3c/4v} + \left(\frac{3Mc}{4 v}\right)t^{-2-\frac{3c}{4v}}\int_{t_c}^{t} t'^{1+\frac{3c}{4v}}\dot\varepsilon(t')dt'.
\end{equation}
For a rapidly expanding kilonova ejecta with velocity $v \approx 0.15c$, the transient boundary term $L(t_c)$ becomes strongly suppressed and can therefore be neglected for $t \gg t_c$. Therefore,
\begin{equation}\label{Luminosity(t)_our_work_t>tc}
    L(t) = \left(\frac{3Mc}{4 v}\right)t^{-2-\frac{3c}{4v}}\int_{t_c}^{t} t'^{1+\frac{3c}{4v}}\dot\varepsilon(t')dt'.
\end{equation}

As the system approaches the late-time limit $(t\to\infty)$, the luminosity will be defined by how fast the integral term grows compared to the power-law term. Taking the limit,  
\begin{equation}
    \lim_{t \to \infty} L(t) = \lim_{t \to \infty} \left(\frac{3Mc}{4 v}\right)\frac{\int_{t_c}^{t} t'^{1+\frac{3c}{4v}}\dot\varepsilon(t')dt'}{t^{2+\frac{3c}{4v}}}
\end{equation}
we note that if the integral term converges, then the limit is simply zero. If the integral diverges then $\dot\varepsilon(t)$ has to fall slower than $t^{-2-\frac{3c}{4v}}\approx t^{-7}$ which is consistent with the heating rates calculated. In that case, the luminosity will be given by
\begin{equation}
    \lim_{t \to \infty} L(t)= \lim_{t \to \infty} \left(\frac{3Mc}{4 v}\right)\frac{\frac{\partial}{\partial t}\int_{t_c}^{t} t'^{1+\frac{3c}{4v}}\dot\varepsilon(t')dt'}{\frac{\partial}{\partial t}t^{2+\frac{3c}{4v}}}=\lim_{t \to \infty} \left(\frac{3Mc}{4 v}\right) \frac{ t^{1+\frac{3c}{4v}}\dot\varepsilon(t)}{(2+\frac{3c}{4v})t^{1+\frac{3c}{4v}}}.
\end{equation}
and 
\begin{equation}\label{lumn3}
    \lim_{t \to \infty} L(t) =  \left(\frac{3Mc}{4 v}\right) \frac{ \dot\varepsilon(t)}{(2+\frac{3c}{4v})}\propto \dot \varepsilon(t).
\end{equation}



This result is of interest because the contribution from previously trapped radiation becomes strongly suppressed at late times. As the ejecta becomes optically thin, the luminosity becomes increasingly sensitive to the instantaneous heating rate rather than to energy accumulated over earlier times. Similar observations have been made in \cite{kasen/2019, wu/2019}. 

\subsubsection{Heat generation rates}
The energy per mass per unit time released by the decay process $x$ of the $i^{th}$ species is denoted as $\dot{\epsilon}_{i,x}(t)$, where $x$ specifies the decay mode, namely $\alpha$ decay, $\beta$ decay, or any other. The total heat generation rate of a particular decay type $x$, then results from summing over all species. Thus,
\begin{equation}\label{heatrate1}
  \dot\epsilon_x (t) = \sum_i \frac{Q_{i,x}}{M} \, \dot{N}_{i,x}(t)
\end{equation}
where $Q_{i,x}$ is the $Q$-value, i.e., energy released per decay; $\dot N_{i,x}$ is the number of decays per unit time or, equivalently, the number of $\alpha$- or $\beta$-particles emitted by the $i^{th}$ nucleus in time $t$; and $M$ is the mass of the ejecta in the case of the present work. 

Assuming that the above summation can be replaced by an integration and the nuclear lifetimes are roughly uniformly distributed in logarithmic intervals of time, LP obtained a power-law behavior, $\dot\epsilon (t) \propto t^{-1}$, for the energy generation rate. In the present work, we shall retain the summation in (\ref{heatrate1}), include a thermalization efficiency, and evaluate $\dot{N}_{i,x}(t)$ to obtain the effective heating rate $\dot{\varepsilon}_x(t)$  (with $x$ = $\alpha$ or $\beta$ decay).

\subsubsection{Thermalization efficiency}

Not all the energy produced in the radioactive decays is converted to thermal energy. This fact will be incorporated using the thermalization efficiencies from \cite{kasen/2019}. Thus, the total effective heating rate, $\dot{\varepsilon}$, is given in the present work by 
\begin{equation}\label{heatrate3}
    \dot\varepsilon (t) =\dot\varepsilon_{\alpha}(t)+\dot\varepsilon_{\beta}(t)=  f_{\alpha}(t) \dot\epsilon_{\alpha}(t) + 
    f_{\beta}(t) \dot\epsilon_{\beta}(t),
\end{equation}
where $f_{\alpha}(t)$ and $f_{\beta}(t)$ are efficiencies for each decay mode, and $\dot{\epsilon}_{\alpha}(t)$ and $\dot{\epsilon}_{\beta}(t)$ are calculated using equation (\ref{heatrate1}). Throughout this work, $\dot{\varepsilon}(t)$ denotes the thermalized (effective) heating rate after inclusion of thermalization efficiencies, while $\dot{\epsilon}(t)$ denotes the raw radioactive energy generation rate before thermalization.

In addition to electrons, the beta decay energy emerges as photons and neutrinos \cite{kasen/2019}. Typically, the energy distribution is approximately $30\%$ for neutrinos, $20\%$ for electrons, and $50\%$ for gamma rays. 
Neutrinos do not thermalize because their energy is not transferred into thermal energy.
Therefore, the efficiency $f_\beta(t)$ takes the form:
\begin{equation}\label{thermalizationbeta}
    f_\beta(t)=0.2f_e(t)+0.5f_\gamma(t), 
\end{equation}
where, 
\begin{equation}\label{fe_efficiency}
    f_e(t)=\frac{1}{1+t/t_b}, 
\end{equation}
and 
\begin{equation}\label{fgamma_efficiency}
    f_\gamma=1-\text{exp}\left[-\frac{t_\gamma^2}{t^2}\right].
\end{equation}
Electrons, due to their mass and charge, thermalize through plasma interactions during the adiabatic expansion according to equation (\ref{fe_efficiency}). Gamma rays, on the other hand, thermalize efficiently only at early times, when the ejecta density is high; see equation (\ref{fgamma_efficiency}). The timescale parameters $t_b$ and $t_\gamma$ depend on the mass and velocity in the following form:
\begin{equation}
    t_b=12.9\left(\frac{M}{0.01M_{\odot}}\right)^{\frac{2}{3}}\left(\frac{v}{0.2c}\right)^{-2} 
    \text{days}
\end{equation}
\begin{equation}
    t_{\gamma}=0.3\left(\frac{M}{0.01M_{\odot}}\right)^{\frac{1}{2}}\left(\frac{v}{0.2c}\right)^{-1} \text{days}.
\end{equation}
We use $v = 0.15 c$ for the velocity of the ejecta and $M = 0.05 M_{\odot}$ for its mass. For $\alpha$ particles, the thermalization is somewhat similar to that of electrons, and is given by
\begin{equation}\label{thermalizationalpha}
    f_\alpha(t)=\frac{1}{\left(1+\dfrac{t}{3t_b}\right)^{\frac{3}{2}}}.
\end{equation}
 Thus, 
\begin{equation}\label{oueffectiveheatrate} 
    \dot\varepsilon_{x} (t) = 
    \sum_i\, f_x(t) \,\frac{Q_{i, x}}{M} \dot{N}_{i,x}(t)\, .
\end{equation}
and the total heating rate due to $\alpha$ and $\beta$ decay is 
$\dot{\varepsilon}(t) = \sum_x \dot{\varepsilon}_{x}(t)$. 
Substituting for $\dot{N}_{i,x}(t)$ by the standard form \cite{chen/2023}, 
\begin{equation}\label{ndot3}
    \dot{N}_{i,x}(t) = B_{i,x} \lambda_{i} \, N_i(t) \, ,
\end{equation}
the effective heating rate is given as, 
\begin{equation}\label{effectheatrate12}
    \dot\varepsilon_{x} (t) = \sum_i\, f_x(t) \,{Q_{i, x} X_i(t) \over m_i} \, 
    B_{i,x} \,\lambda_{i} 
\end{equation}
with $x$ denoting either $\alpha$ or $\beta$ decay and $B_{i,x}$ the branching fraction of the species $i$ to the kind of decay $x$. Here, the number $N_i$ of a given nuclear species at time $t$ was written as $N_i = M_i/m_i$ (where $m_i$ is the mass of the nucleus of species $i$, and $M_i$ the total mass of all nuclei of species $i$), leading to $N_i = X_i M/m_i$, where $X_i = M_i /M$ is the mass fraction of the species $i$ and $M$ the total mass of the ejecta. In equation (\ref{effectheatrate12}), the $Q$-values are taken from \cite{nndc}, while $X_i(t)$ are obtained using the standard network code WinNet \cite{reichert/2023} as explained in the next section. {An interesting prospect is to study the effect of a different energy partition among neutrinos, photons, and electrons. Given the lack of experimental data for the hundreds of nuclei involved, one would rely on theoretical models (see e.g. \cite{Mumpower:2025jjm} for the expected spectra). Future work could explore the sensitivity of the heating rate to different models of this energy distribution. Here, we limit ourselves to the distribution proposed by \cite{kasen/2019} as was summarized above.}
In the present work, we restrict the calculations to heating due to $\alpha$ and $\beta^-$ decays. Our primary objective is to assess the sensitivity of kilonova heating rates and luminosity curves to different $\alpha$- and $\beta$-decay prescriptions. For this reason, additional contributions from spontaneous fission are deferred to future work.

\subsubsection{Nuclear abundance and thermodynamic evolution treatment}\label{sec:winnet_calculation}

We follow the nuclear abundance evolution with the single-zone reaction network \textsc{WinNet} \cite{reichert/2023}, which integrates implicitly the coupled system
\begin{equation}
\dot{Y}_i \;=\;
\sum_{j} c^{(i)}_{j}\,\lambda_j\,Y_j
\;+\;
\sum_{j,k} c^{(i)}_{jk}\,\rho N_A \langle\sigma v\rangle_{jk}\,Y_j Y_k
\;+\;\dots,
\label{eq:network}
\end{equation}
where $Y_i = X_i/A_i$ is the molar abundance of species $i$, $\lambda_j$ collects the one-body rates (here $\beta^-$ and $\alpha$ decays), $\langle\sigma v\rangle_{jk}$ the two-body rates, and the $c^{(i)}$ are the stoichiometric coefficients. The decay rates enter equation \eqref{eq:network} in the standard seven-parameter Reaclib form
\begin{equation}
\lambda(T_9) \;=\;
\exp\!\Big[\,a_0 + \sum_{k=1}^{5} a_k\,T_9^{(2k-5)/3} + a_6\ln T_9\,\Big],
\label{eq:reaclib}
\end{equation}
which, for the temperature-independent ground-state $\beta^-$ and $\alpha$ decays considered here, reduces to a constant rate fixed by a single coefficient, $\lambda = e^{a_0}$, i.e.
\begin{equation}
a_0 \;=\; \ln\!\Big(\frac{\ln 2}{t_{1/2}}\Big).
\label{eq:a0_map}
\end{equation}
Equation~\eqref{eq:a0_map} is the channel through which the empirical half-life prescriptions are injected. For each formula, we evaluate $t_{1/2}$ and overwrite the corresponding $a_0$ entry in the rate file, leaving all other reaction channels untouched. The different prescriptions for the decay rates and their impact on the results are examined in section \ref{section_decayrates} and \ref{heatrates}. 
{Our analysis focuses on the sensitivity of the heating rates to different $\alpha$- and $\beta^{-}$-decay prescriptions. All results presented in sections~\ref{section_decayrates}--\ref{rol_nucleai} are obtained under a fixed set of initial conditions, which are described below. Since different thermodynamic trajectories may lead to different network evolution histories, section~\ref{sensitivity_traj} extends the analysis to an ensemble of 120 trajectories, allowing us to assess whether the sensitivity to the decay prescription persists across a broader range of astrophysical conditions consistent with dynamic ejecta. The results confirm that the choice of decay prescription has a systematic impact on the heating rate across the ensemble. The magnitude of this impact is nevertheless trajectory-dependent. Although the ensemble mean shows a prescription dependence, some trajectories characterized by
$Y_{e,0} \gtrsim 0.15$, low actinide production, show no
appreciable sensitivity.}

{The representative trajectory is initialized with the thermodynamic conditions
$T_0 = 10\,\text{GK}$, $\rho_0 = 8.7 \times 10^{12}\,\text{g\,cm}^{-3}$, and
$Y_e = 0.0348$, taken from hydrodynamical simulations of dynamical ejecta reported in~\cite{korobkin/2012,Rosswog/2013,Piran/2013}. The abundance pattern resulting from these conditions reproduces the second and third r-process peaks, and it is highly robust since the electron fraction is considerably low. The final abundance pattern for the 120 parametric trajectories is presented in section \ref{sec:results}.}  
{
Our reference calculation uses the JINA REACLIB library \cite{cyburt/2010}, supplemented by the theoretical weak rates of \cite{langanke_rate_2001} and the electron chemical potential of \cite{timmes_accuracy_1999}. Fission is treated with $\beta$ delayed rates from \cite{mumpower__2022}, neutron-induced rates from \cite{panov_neutron-induced_2010}, and spontaneous fission rates from the semi-empirical formula of \cite{khuyagbaatar_spontaneous_2020} combined with the barriers of \cite{moller_fission_2015}; fragment distributions follow \cite{panov/2001}. Screening corrections are taken from \cite{kravchuk_strong_2014}, and neutrino losses from the theoretical weak-rate tables together with ENSDF data \cite{brown_endfb-viii0_2018}.
Because the hydrodynamical simulation is tabulated only out to $5.4\,\text{ms}$ after the merger, the thermodynamic evolution beyond this point is generated internally by \textsc{WinNet}, and is evolved, including self-heating using the Timmes EOS from \cite{timmes_accuracy_2000}. The previous procedure is described in detail in section \ref{sec:heating}. In order to make a fair comparison, all calculations are advanced along the prescribed thermodynamic trajectory, taken from the example. Therefore, differences in the abundance evolution and in the resulting heating are attributable to the adopted decay prescriptions rather than to the hydrodynamic conditions.}

\subsection{Multicomponent semi-analytical model}
In an attempt to model all available kilonova data in the ultraviolet, optical, and near-infrared (UVOIR) range, the authors in Ref. \cite{villar/2017} presented multi-component models in which the components had different opacities corresponding to theoretical expectations for different ejecta compositions. Specifically, they explored spherical two- and three-component models with different values of the blue, red, and purple opacities and an asymmetric three-component model. The opacities depend on the fraction of lanthanides in the ejecta. Starting with an analytical model, initially proposed by Metzger \cite{metzger/2017}, parametrizing the total heating rate, $\dot\epsilon(t)$, as in \cite{korobkin/2012} and including the thermalization efficiency from \cite{barnes/2016}, the authors find the bolometric luminosity to be
\begin{equation}\label{lumin_villar}
    L(t) = {1 \over t_d^2}\, \exp\biggl ( {-t^2 \over t_d^2} \biggr )\, \int_0^t \,t^{\prime} \,\exp \biggl ( {t^{\prime 2}\over t_d^2}\biggr )\,
    \dot\epsilon (t^{\prime}) \, f_{tot}(t^{\prime})\,  dt^{\prime} \, ,  
\end{equation}
where $t_d = \sqrt{2 \kappa M /\beta v c}$ with $\beta$ = 13.4, a dimensionless constant related to the ejecta mass geometric profile. The total thermalization efficiency is taken from a fit in \cite{barnes/2016} to be 
\begin{equation}\label{thermaleff_villar}
    f_{\rm tot}(t) = 0.36 \, \biggl [ e^{-at} + { \ln{(1 + 2 bt^d)}\over2bt^d}\biggr ]
\end{equation}
and 
\begin{equation}\label{korobkinrate}
    \dot\epsilon(t) = 4 \times 10^{18} \, \biggl [ 0.5 - \pi^{-1} \arctan \biggl ( {t - t_0 \over \sigma}  \biggr) \biggr ]^{1.3} \,{\rm erg \, s^{-1}}
\end{equation}
as in \cite{korobkin/2012}. The above choice of 1.3 in the power law of $t$ is representative of the energy generation rate of electrons and $\gamma$ rays \cite{hotokezaka/2016}. However, $f_{tot}(t)$, taken from \cite{barnes/2016}, is the total thermalization efficiency of $\alpha$-, $\beta$-particles, fission fragments, and $\gamma$ rays. In the different 2- and 3-component models considered by the authors, the values of the opacities, $\kappa$ (for the blue, red, and purple components), are fitted constants. The latter are fitted from an assembly of extensive observational data from several references. Note that equation (\ref{lumin_villar}) is similar to equation (\ref{lumin_t<tc}) given by Li and Paczynski except for the parameter $\beta$ in place of $\pi$ in (\ref{lumin_t<tc}).

\subsection{Analytical model of Waxman et al.}
In contrast to the models discussed above, Ref. \cite{waxman/2018} considers a time-dependent opacity $\kappa = \kappa_M (t/t_M)^{\gamma}$, where $t_M$ is the time at which photons begin to escape, on a dynamical timescale, from the slowest part of the ejecta. The authors consider a spherical ejecta with a velocity profile $v(m) = v_M m^{-\alpha}$, where $v_M$ is the characteristic velocity of the slowest parts of the ejecta and $m = \tilde{m}/M$. In the latter, $\tilde{m} = \int_r^{\infty} 4 \pi r^2 \rho(r) dr$ is the integrated mass measured from the outer edge and $M$ is the total ejecta mass. Defining the diffusion sphere as the location within the ejecta where the optical depth is $c/v$, and {$t_M$ as the time at which the diffusion sphere reaches $m=1$}, 
\begin{equation}\label{tm_waxman}
t_M^2 = { 1 \over 4 \pi (1 + 2 \alpha)} \, {\kappa_M M \over c v_M}\, .
\end{equation}
The time $t_{ph}$ at which the entire ejecta is optically thin is given in terms of $t_M$ as
\begin{equation}
    t_{ph} = t_M \biggl ( {c \over v_M } \biggr ) ^{1/(2-\gamma)} \, . 
\end{equation}
It is interesting to note that in the limit of $\gamma \to 0$ and  $\alpha \to 0$, i.e. 
when the velocity and opacity are constant, $t_{ph} = \sqrt{\kappa_M M /(4 \pi v_M^2)}$, which is in close agreement with equation (\ref{crittime}), the critical time $t_C$ of the LP model. The small difference of a factor of $\sqrt{3}$ arises since the LP model assumes the photons to be produced at a fixed distance. At the same time, $t_{ph}$ takes into account a contribution integrated over a distance.

The heat generation rate, assuming a uniform radioactive energy release per unit mass, is given as a power law
\begin{equation}\label{dotepsilon_waxman} 
\dot{\epsilon}(t) = \dot\epsilon_M (t/t_M)^{-\beta} \, ,
\end{equation}
with $1.1 \le \beta \le 1.4$. This model of Waxman {\it et al.} assumes that most of the energy is generated by $\beta$ decay and hence considers the energy deposition only by electrons and positrons. The heating rate, which eventually relates to the luminosity, is given by modifying the above $\dot{\epsilon}(t)$ with an $m$-dependent thermalization efficiency as
\begin{equation}\label{effheatrate_waxman}
\dot\varepsilon_d(t,m) = (1 - f_{\nu \gamma}) \, f_{ed}(m) \,\dot{\epsilon}(t)\, ,  
\end{equation}
{Here, $f_{\nu \gamma}$ is the fraction of the total decay energy carried away by neutrinos and gamma rays, whereas $f_{ed}(m)$ is the fraction of the remaining energy, carried by electrons and positrons, that is deposited in the ejecta through thermalization.} We refer the reader to \cite{waxman/2018} for details regarding $f_{ed}(m)$, which is also time-dependent, in principle. Analytical expressions for the luminosities at different time scales are provided, and the authors claim that the ultraviolet and infrared emission of GW170817 is well reproduced.

\subsection{Semi-analytical \texttt{xkn} model}\label{xknmodel}
Without going into the details (which can be lengthy and involved), we end this section with the mention of a semi-analytical model \texttt{xkn} which starts with the characterization of the merger ejecta and employs the results of recent efforts in nuclear astrophysics and atomic physics in terms of inputs for the kilonova model \cite{ricigliano/2024}. The model considers four different cases by combining constant and power-law behaviors for the opacity and thermalization efficiency along with a power-law and exponential heating rate. For example, one combination is
\begin{equation}\label{xkn_1}
    \dot\epsilon(t) = \dot\epsilon_0 \biggl ( {t \over t_0} \biggr )^{-\alpha}\, ,\,\,\,\,\,
    f_{th}(t) = f_{th,0} \biggl( {t\over t_0} \biggr )^{-\beta}
\end{equation}
and another with constant thermalization efficiency, and the following heating rate is
\begin{equation}\label{xkn_2}
    \dot\epsilon(t) = \dot\epsilon_0 \biggl ( {t \over t_0} \biggr )^{-\alpha}\, + B\, e^{-t/\beta} \,.
\end{equation}
Separate expressions for luminosity with optically thick and thin ejecta are provided.

\subsection{Heating rates in literature}\label{heatingrates_models}
\begin{figure}[h]
    \centering
    \includegraphics[width=0.65\textwidth]{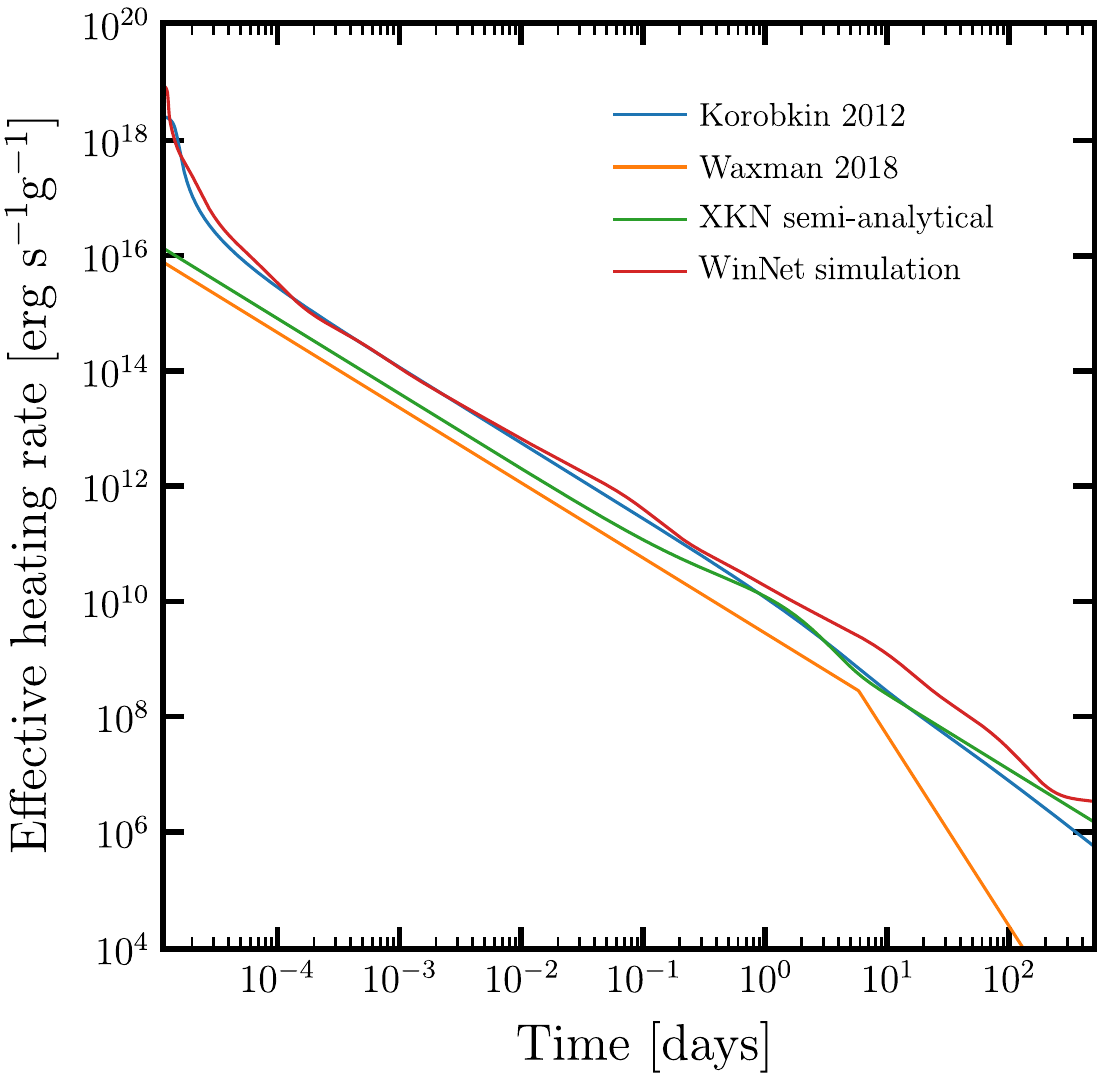}
    \caption{Effective heating rates from analytical models and a representative simulation.
    The blue line corresponds to the fit formula proposed in \cite{korobkin/2012}, which corresponds to equation (\ref{korobkinrate}). 
    The red line corresponds to the heating rates generated by WinNet \cite{reichert/2023} described in section \ref{sec:winnet_calculation}. The heating proposed in the xkn semi-analytical model corresponds to a superposition of a power-law plus an exponential decay law described in section (\ref{xknmodel}). The heating model from Waxman corresponds to a power-law heating with two different regimes (see text for details). }
    \label{fig:heating-model-comparison}
\end{figure}

Before analyzing the heating rates evaluated using the MLP model presented in subsection \ref{LPM}, let us compare the effective heating rates evaluated using the analytical models of the previous subsections. The overall agreement between the different literature models and the representative WinNet simulation indicates that these approaches reproduce the expected global behavior of r-process heating over several orders of magnitude in time, while preserving sensitivity to late-time deviations associated with individual nuclei. The  deviations mainly appear at early times ($\sim 10$ s) and at late times ($\gtrsim 10$ days). Figure \ref{fig:heating-model-comparison} shows the effective heating rate, $\dot{\varepsilon}(t)$, on a time scale of 1 s to 500 days.
This general agreement is expected, since the radioactive heating rate in r-process ejecta is commonly approximated by a power-law behavior $\dot{\varepsilon}(t)\propto t^{-x}$, with $1 \leq x \leq 1.4$ in the literature. Such a form was originally proposed by Metzger et al.~\cite{metzger/2010}, based on physical arguments related to $\beta^{-}$ decay. The authors considered a large set of exponentially decaying nuclei and argued that, at a given time $t$, the energy generation is dominated by nuclei whose decay rates satisfy $1/\lambda\sim t$. Under this assumption, they showed that the heating rate follows $\dot{\varepsilon}(t)\propto t^{-1.4}$. Remarkably, this result is very close to the behavior obtained from r-process reaction network calculations by Korobkin et al.~\cite{korobkin/2012}.

The statistical argument supporting the power-law behavior weakens when only a small number of species contribute to the heating, which is typically the case at late times, as we will see in section \ref{rol_nucleai}. As a result, the effective heating rate can deviate from a power law, depending on the abundances of the relevant nuclei present in the network. Since these abundances depend on the decay paths followed by the nuclei, the adopted decay-rate prescription {becomes one of the major factors that determines} the detailed behavior of the heating rate. Therefore, in the following sections we first present a brief analysis of the decay-rate prescriptions used and then implement them in the reaction network. In Figure \ref{fig:heating-model-comparison},
we present a comparison of some of the available heating rates in the literature, based on the analytical models described above. The literature curves correspond to Korobkin et al. (2012) \cite{korobkin/2012} [equation (\ref{korobkinrate}) with the thermalization efficiency of equation (\ref{thermaleff_villar}), i.e., $\dot\varepsilon(t) = \dot{\epsilon}(t) f_{tot}(t)$, as discussed in Ref. \cite{villar/2017}], Waxman et al. (2018) [equation (\ref{effheatrate_waxman}) as in Ref. \cite{waxman/2018}], and Ricigliano et al. (2024) [equation (\ref{xkn_2}) with the thermalization efficiency of (\ref{xkn_1}), i.e., $\dot{\varepsilon}(t) = \dot{\epsilon}(t) f_{th}(t)$, as in Ref. \cite{ricigliano/2024}]. Note that in principle, one should not expect these curves to agree with one another since they represent contributions from different decays. However, we present this comparison since these are heating rates used in those works for the evaluation of luminosities.

\begin{figure}[h]
    \centering
    \includegraphics[width=1\linewidth]{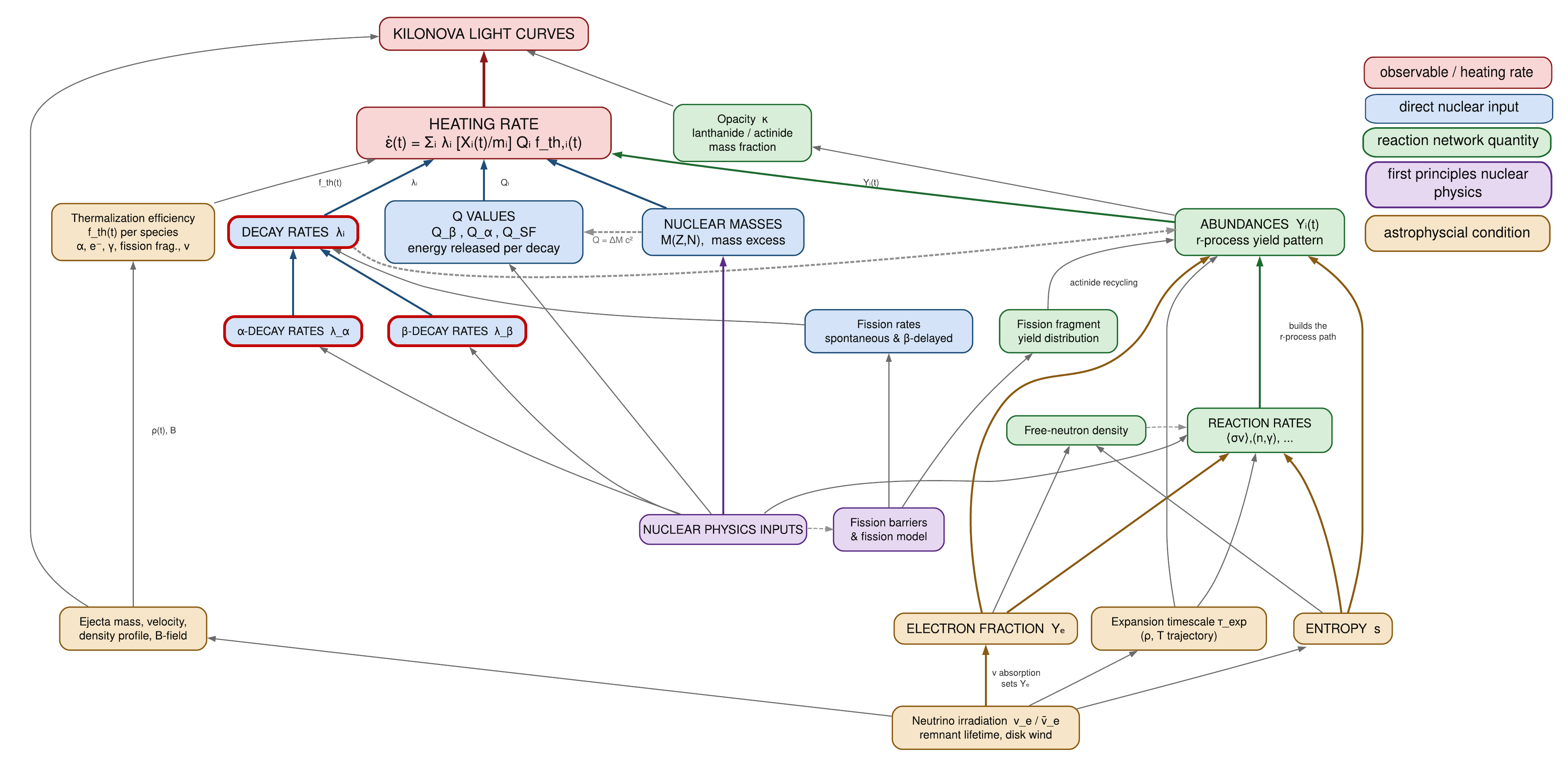}
    \caption{Nuclear physics and astrophysical inputs to the kilonova heating rate. Arrows read ``influences" and point upward from a quantity to what it affects, so the observable is at the top and the microphysics at the bottom; solid arrows connect successive layers, dashed arrows mark same-layer or feedback couplings. Writing the specific heating rate as Eq.  \ref{effectheatrate12} makes its three controlling families explicit: the Q values (set by nuclear masses), the composition $X_i(t)$, and the decay rates $\lambda_i$. Colors group boxes by type (see legend); red borders mark the decay rates whose empirical formulae are varied in this work, which affect $\dot\varepsilon(t)$ both directly and through the abundances.}
    \label{fig:DAG_dependencies}
\end{figure}

{A comment on the different factors affecting the heating rates is in order here. 
It is obvious from Eq. (\ref{effectheatrate12}) that the heating rate depends 
on the $Q$ value, decay rate and the abundance of a given nuclide. However, these 
quantities in turn depend on the initial conditions in the abundance evolution, reaction rates, and mass models as shown schematically in Fig \ref{fig:DAG_dependencies}. The sensitivity of the heating rates to the electron fraction $Y_e$, initial specific entropy, and expansion time scale was investigated in \cite{lippuner/2015} with a focus on the lanthanide production in $r$-process nucleosynthesis. One of the interesting findings was that though the lanthanide production and heating rate are individually strongly correlated with $Y_e$, they are not so strongly correlated with each other. The impact of nuclear uncertainties was found to be modest on the early-time heating rate in \cite{kullmann/2023} but large on the late-time heating, with the dependence emerging strongly from fission properties.  Ref. \cite{zhu/2021} found a strong sensitivity of the heating rates to nuclear inputs such as mass models, spontaneous fission rates, and fission fragment distributions at 1 day post-merger.
}

\section{$\alpha$ and $\beta$ decay rates in r-process nucleosynthesis} \label{section_decayrates}
\begin{figure}[h]
    \centering
    \includegraphics[width=0.8\textwidth]{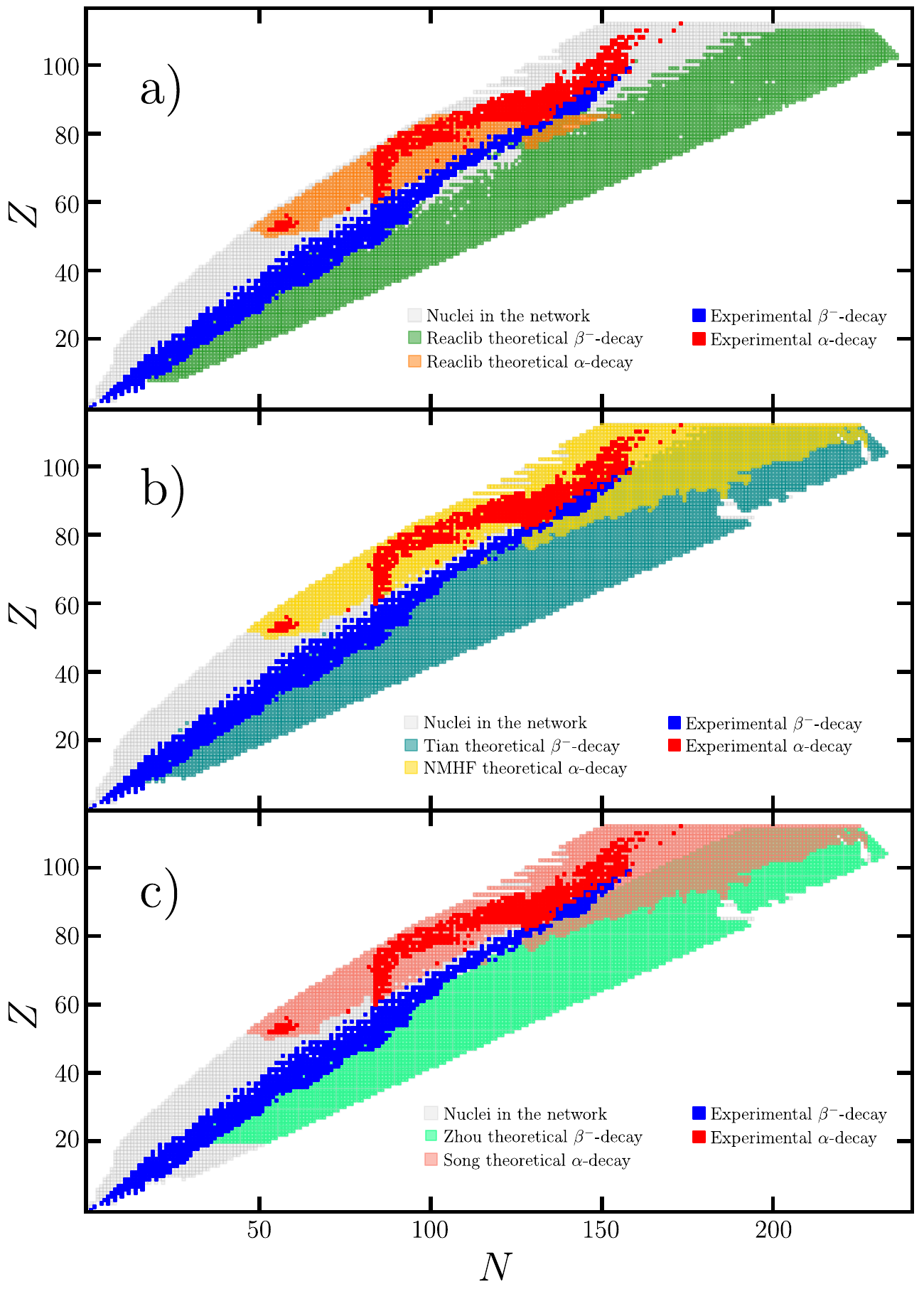}
    \caption{Region of the nuclear chart where decay rates from the empirical formulas for $\alpha$ decay rates (yellow in (b) and pink in (c)), $\beta$ decay rates (cyan in (b) and green in (c)), theoretical ones from JINA Reaclib on $\alpha$ (orange in (a)) and $\beta$ decay rates (green in (a)), and experimental data on $\alpha$ (red) and $\beta$ (blue) decay rates are available. The grey area indicates the entire range of nuclei available in WinNet.}
    \label{fig:decay-rate-coverage}
\end{figure}

\begin{figure}[h] 
    \centering
    \includegraphics[width=1\textwidth]{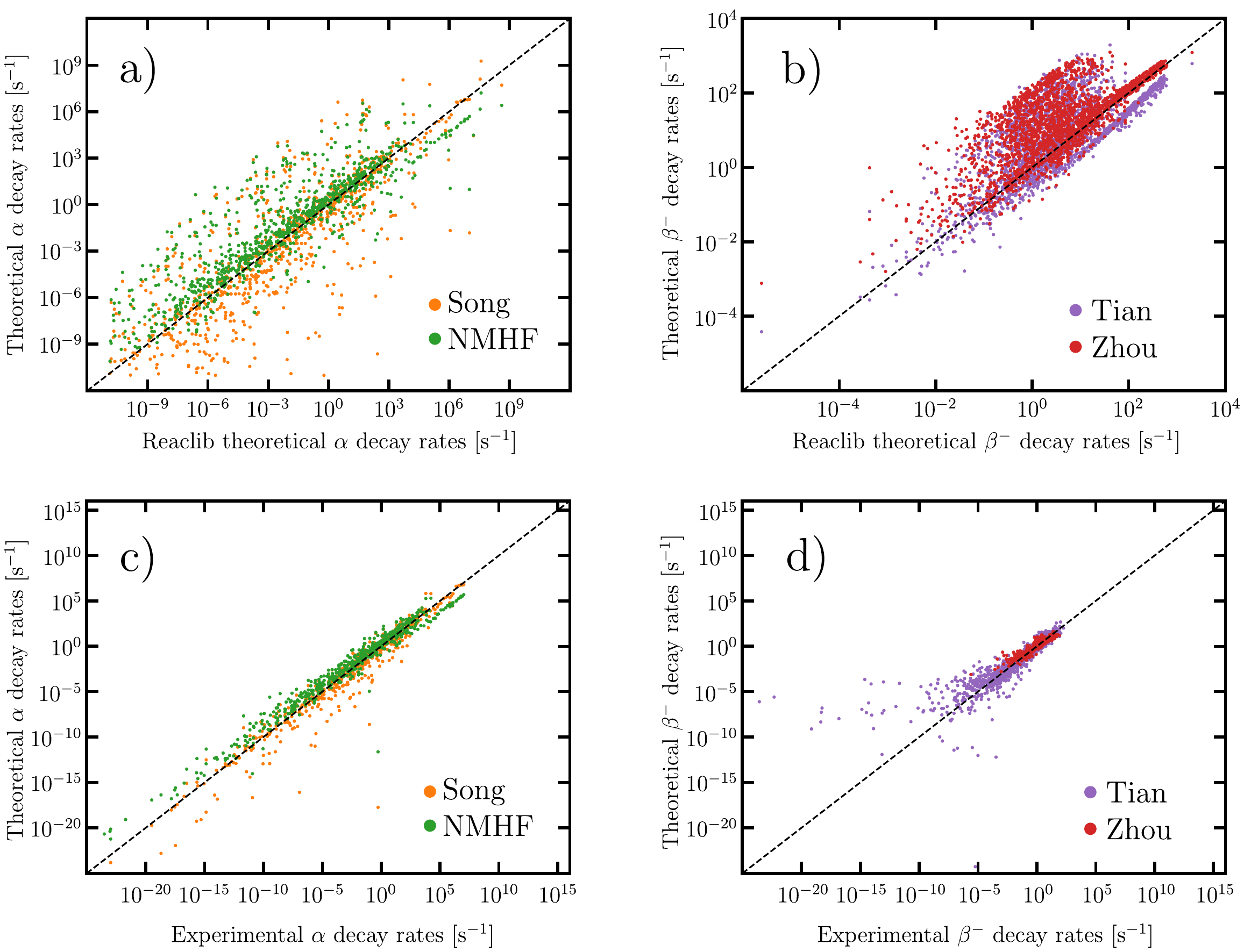}
    \caption{The subfigures in the upper panel are a comparison of theoretical decay rates (predictions of empirical formulae) with the theoretical decay rates of the JINA Reaclib database. In (a), theoretical $\alpha$ decay rates from \cite{sharma/2021} (NMHF) and \cite{luo/2022} (Song) are compared with the Reaclib rates. (b) shows a comparison of the theoretical $\beta$ decay rates from \cite{tian/2025} (Tian) and \cite{zhou/2017} (Zhou) with the Reaclib rates. Subfigures (c) and (d) are a comparison of the empirical formulae with experiment. In (c), we show a comparison of the Song and NMHF empirical formulae with known experimental $\alpha$ decay rates, and (d) compares the predictions of the Tian and Zhou formulae with the experimental $\beta^{-}$ decay rates. }
    \label{fig:decay-rate-comparison}
\end{figure}

Nuclear decay rates play an important role in the nucleosynthesis reaction networks. In the absence of experimental data across the entire region of the nuclear chart traced by the r-process path, it is common to use theoretical inputs in the network codes for abundance evolution when necessary. Decay rates are also an essential input in calculating effective heating rates. In order to investigate the sensitivity of the heating rates to these inputs both in general and in the context of the present work, we examined the decay rates from the JINA Reaclib database \cite{cyburt/2010}, empirical $\alpha$-decay formulas proposed in \cite{sharma/2021} and \cite{luo/2022}, and empirical $\beta^{-}$-decay formulas proposed in \cite{tian/2025} and \cite{zhou/2017}. Figure \ref{fig:decay-rate-coverage} displays the regions of the nuclear chart covered by each of the empirical formulae and the JINA Reaclib database. The red and blue squares indicate, respectively, the regions in which the experimental decay rates for $\alpha$ and $\beta^-$ decay are available. The green and orange regions in Figure \ref{fig:decay-rate-coverage}(a) show the regions covered by the JINA Reaclib database for the $\beta^-$ and $\alpha$ decay rates, respectively. In Figs \ref{fig:decay-rate-coverage} (b) and (c), the regions covered by the empirical formulae of \cite{sharma/2021} (NMHF), \cite{luo/2022} (Song), \cite{tian/2025} (Tian), and \cite{zhou/2017} (Zhou) are observed. The choice of these empirical formulae was based on the fact that they cover a region of the nuclear chart similar to that of the Reaclib database.
{
To assess the validity of the empirical formulae, in Figs \ref{fig:decay-rate-comparison} (a) and (b), we compare their predictions with the theoretical decay rates in the JINA Reaclib database\footnote{The Reaclib alpha decay rates are temperature dependent and the comparison here is with rates at 1 GK which come closest to experimental data}, which are used here as a reference set and are not themselves validated in this work. Since the differences with respect to the Realiclib rates are sizeable, the empirical formulae are then tested directly against the available experimental data in Figs \ref{fig:decay-rate-comparison}(c) and (d).} One can infer the following from Figs \ref{fig:decay-rate-comparison} (c) and (d): the empirical $\alpha$-decay formulas from Refs \cite{sharma/2021, luo/2022} reproduce the available experimental data reasonably well, and in the case of $\beta^{-}$ decay, the rates predicted by Tian \cite{tian/2025} show larger deviations when compared with those obtained using the Zhou prescription \cite{zhou/2017}. However, the Zhou formula does not cover the full range of nuclei explored by Tian.

Whenever available, experimental data on decay rates are used in our calculations of the heating rates. 
{We will also see later that the results are not sensitive to the theoretical alpha decay rates since the experimental rates are available for most of the major contributors and when the need to use the theoretical rates arises, these rates are quite small and do not contribute significantly.}
Hence, we do not expect a big difference in calculations using different theoretical decay rates in the case of $\alpha$ decay.


\section{Effective Heating Rates for Different $\alpha$- and $\beta$-Decay Prescriptions}\label{heatrates}

\begin{figure}[h]
    \centering
    \includegraphics[width=0.85\textwidth]{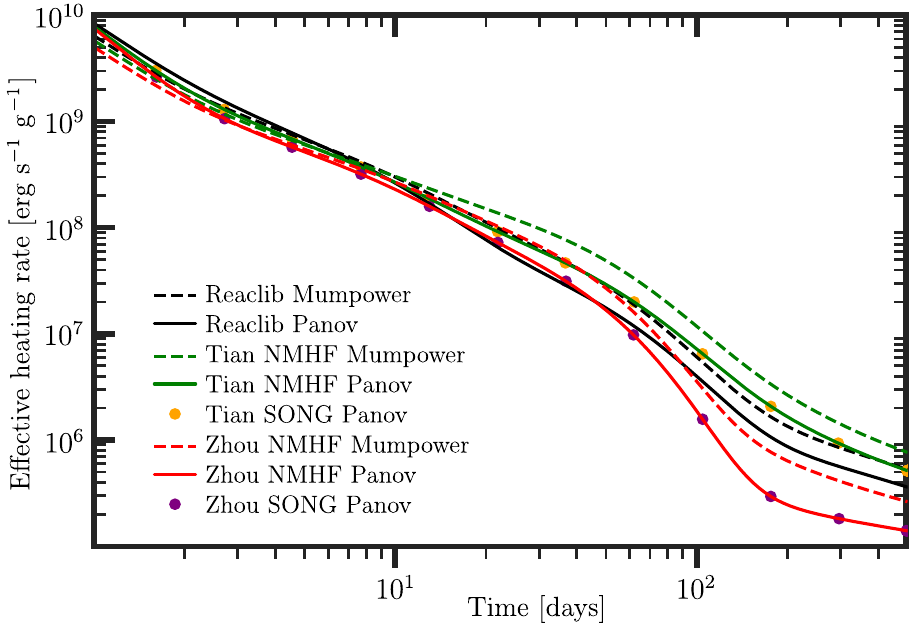}    
    \caption{The total $\alpha$ and $\beta$ decay heating rates evaluated in the MLP model as in equation (\ref{effectheatrate12}) using abundances generated with WinNet. The first two labels, such as Tian NMHF, indicate the empirical formula used for $\beta$ and $\alpha$ decay, respectively. The third label, such as Panov \cite{panov/2001} or Mumpower \cite{mumpower/2020}, indicates the choice of fission fragment distribution in the network evolution. The simulation JINA Reaclib represents the full simulation of $\alpha$ plus $\beta$ decay heating rates as done by WinNet. {Details of the WinNet calculation are provided in Sec.~\ref{sec:winnet_calculation}.}}
    \label{fig:total-heating-rates}
\end{figure}

Our objective in this section is to assess the impact of different prescriptions for $\alpha$- and $\beta$-decay rates on the effective heating rate and to quantify how $\dot{\varepsilon}(t)$ varies between models. 
In addition, to calculate the abundances used in equation (\ref{effectheatrate12}), the network evolution is performed using different prescriptions for the fission-fragment distributions in order to check the sensitivity of the results to the network inputs. The results are shown in Figure~\ref{fig:total-heating-rates}.
\begin{figure}[h]
    \centering
    \includegraphics[width=0.85\textwidth]{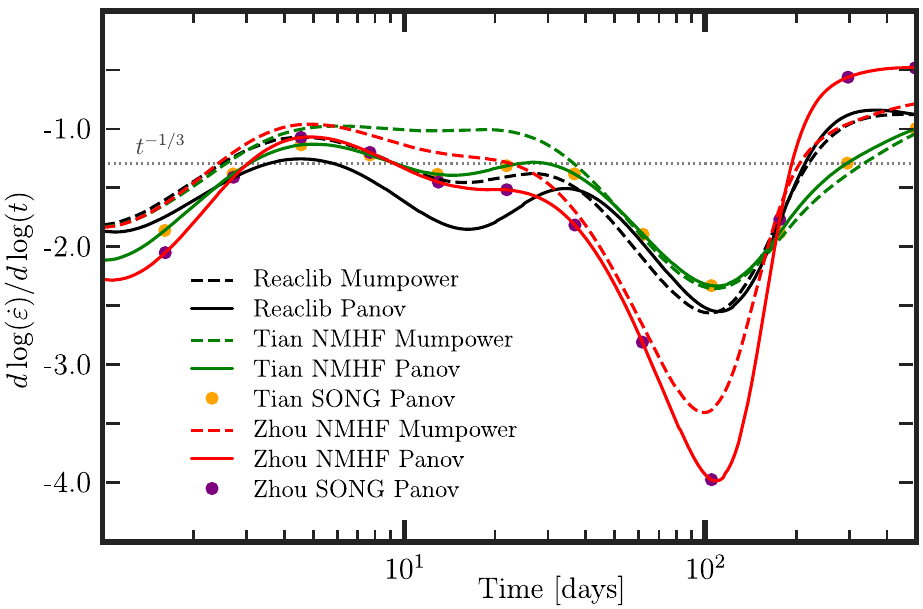}    
    \caption{Local logarithmic slope as a function of time for each calculation in Figure \ref{fig:total-heating-rates}.}
    \label{fig:heating-rate-slopes}
\end{figure}

Our results show that the main differences between heating rates with different prescriptions of the $\alpha$ and $\beta$ decay rates appear at late times, where the heating curves exhibit fluctuations and noticeable slope changes. In Figure \ref{fig:heating-rate-slopes} the local logarithmic slope ${\partial( log(\dot\varepsilon))}/{\partial (log(t))}$ is shown for each calculation in Figure \ref{fig:total-heating-rates}. We expect a power-law behavior to display a constant line on the log-plot in Figure \ref{fig:heating-rate-slopes}. However, these curves display irregular forms such that the slope displays a variation from $t^{-1}$ to almost $t^{-4}$ behavior of the effective heating rates. The variations in the curves in Figure \ref{fig:total-heating-rates} using empirical formulae by Tian \cite{tian/2025}, Zhou \cite{zhou/2017} for $\beta$ decay and NMHF \cite{sharma/2021}, and Song \cite{luo/2022} for $\alpha$ decay arise primarily from the different prescriptions adopted for $\beta^{-}$-decay rates. Changing the empirical formulas for $\alpha$-decay does not produce significant differences in the heating rate behavior {at late times, and at earlier times the effect is subdominant compared to other channels. This} insensitivity to the prescription of empirical $\alpha$-decay formulae can be understood from the fact that the nuclei covered by the theoretical formulae, { at the relevant time scales,} lie mostly {on a path where the experimental rates are known}. Although $\alpha$ decay becomes more relevant at late times compared to $\beta^{-}$ decay, see figure \ref{fig:isotope-heating-approach-ii}, the nuclei that dominate the heating in this regime have experimentally determined decay rates, which reduces the impact of the theoretical $\alpha$-decay prescriptions.

Let us recall that the characteristic power-law behavior of the effective heating rate results from the cumulative contribution of many nuclear species, each undergoing exponential decay with different lifetimes. When only a few species dominate heating at particular times, the statistical averaging that sustains the power-law trend weakens, leading to visible deviations and fluctuations. At the same time, the nuclei that dominate heating are also determined by the adopted $\beta^{-}$-decay rate prescription, since this choice modifies the decay paths and therefore the resulting abundance distribution.

The next step is therefore to identify the nuclear species that dominate the heating for each $\beta^{-}$ decay rate prescription and to quantify how their individual contributions shape the overall behavior of the heating rate. The results in Figure \ref{fig:total-heating-rates} are sensitive at late times to the fission fragment distribution used in generating the abundances used in the heating rates. The sensitivity depends on the particular model used for the $\beta^-$ decay rates.

Dependence of kilonova modeling on the theoretical beta decay rates obtained using (i) the finite amplitude method with Skyrme density functionals, (ii) a covariant density functional theory approach with Gogny interactions, and (iii) a finite range droplet model in a quasiparticle random phase approximation to obtain $\beta^-$ strength functions, for neutron-rich species, was investigated in \cite{lund/2023} up to 40 days. The authors found that the differences in beta-decay rates evaluated in the different theoretical models are responsible for changes in nuclear heating on timescales of a few days. {Using as baseline the beta decay rates based on the finite range drop model of Ref. \cite{2019ADNDT.125....1M}, the authors found an increment in the} average bolometric luminosity between 1 and 10 days post-merger. In contrast to this finding, the empirical models of the present work display little sensitivity between 1 and 10 days and a rather large one between 10 and 400 days. For a comparison of the $\alpha$ and $\beta$ decay heating rates using different mass models along with Gaussian or symmetric fission fragment distributions, we refer the reader to \cite{barnes/2021}. Heating rates produced by the $\beta$ decay and $\alpha$ decay of $r$-process elements for lanthanide-rich ejecta with different binary neutron star merger models can be found in \cite{liu/2025}. 

\section{Role of specific nuclei}\label{rol_nucleai}
The effective heating rate per unit mass for a specific isotope $i$ is denoted as $\dot{\varepsilon}_i(t)$. By isolating $\dot{\varepsilon}_i(t)$ for each contributing species, it becomes possible to analyze the individual impact of each isotope on the overall heating curve. The importance of each species is determined by its energy rate fraction, defined as $\dot\varepsilon_{i,x}(t)/\dot\varepsilon(t)$, where $\dot\varepsilon(t)$ is the total effective heating rate and is evaluated using (\ref{effectheatrate12}).  
Analyzing the contribution of each decay mode separately, we find that $\alpha$ decay dominates the heating at late times in all calculations. 
{Though the dominance is similar with the Reaclib and Tian decay rates, the results with the Zhou prescription show a less pronounced dominance. 
This similarity (of Tian and Reaclib) and the difference (of Zhou from the previous two) originate from the decay rates shown in Fig. \ref{fig:decay-rate-comparison}.
The latter leads to different nuclei being responsible for the late-time heating. Apart from this, we will see below that the major contributors using the Tian and Reaclib rates are long-lived nuclei, whereas those using the Zhou rates are short-lived, with longer chains leading to a slightly different late-time behavior.}   


\subsection{Leading $\alpha$ emitters}

\begin{figure}[H]
    \centering
    \includegraphics[width=\textwidth]{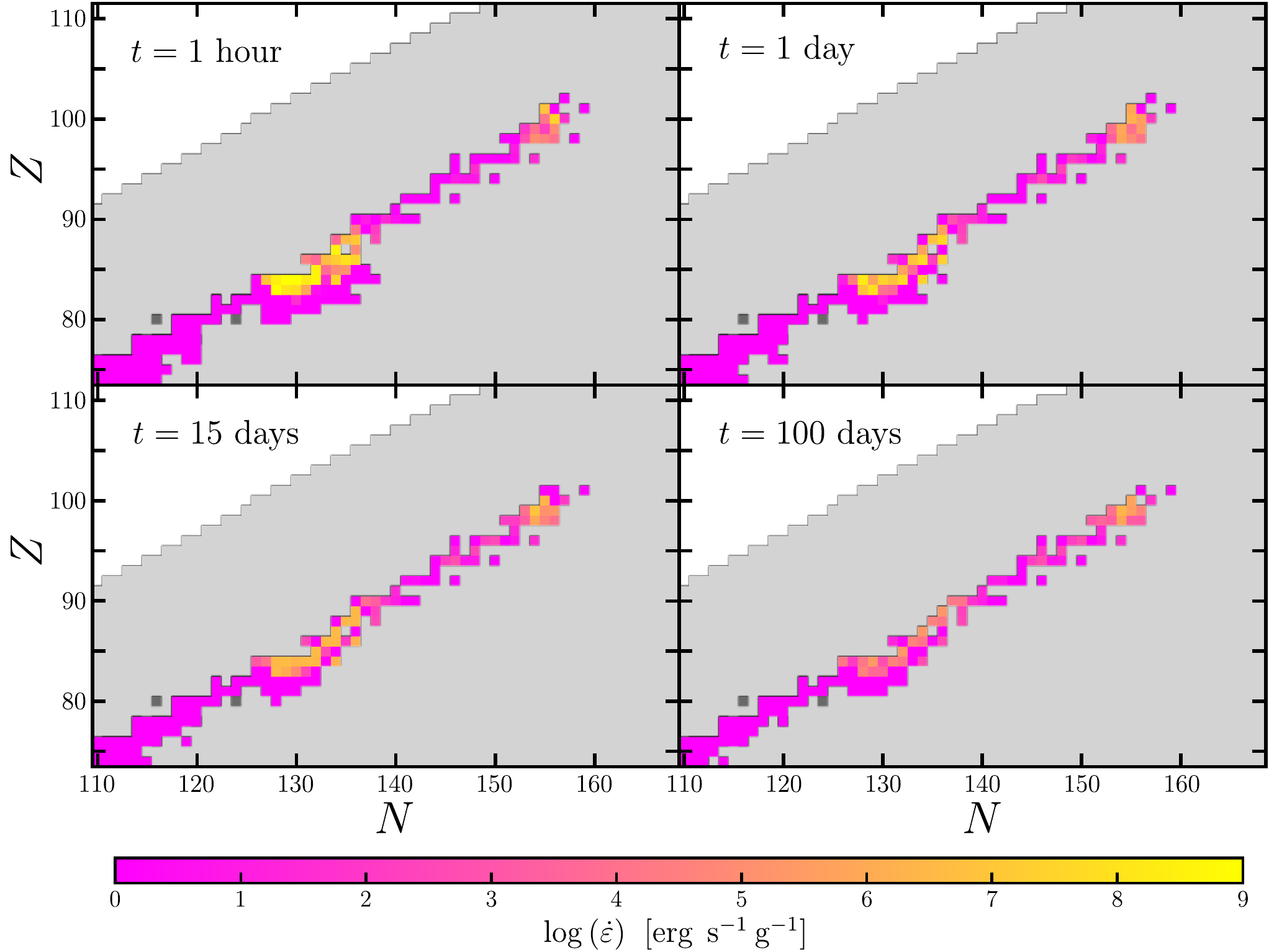}
    \caption{Evolution of the distribution of the $\alpha$ effective heating rate contribution through the chart of nuclides with decay rates taken from the Reaclib  {and the Panov model of the fission fragment distribution.} {Details of the WinNet calculation are provided in Sec.~\ref{sec:winnet_calculation}.}}
    \label{fig:alpha-heating-nuclide-chart}
\end{figure}
We begin the discussion in this section by first examining in Figure \ref{fig:alpha-heating-nuclide-chart} the time evolution of the heating rate due to $\alpha$ decay through the chart of nuclides. The major contributions come from a few nuclear species rather than a statistical ensemble. At late times, most of the contribution comes from nuclei between $Z$ = {82} to 100 and $N$ = {126} to {157}. The figure displays the calculation using the Reaclib decay rates, but the global picture does not change significantly for different prescriptions of the decay rates.
A similar figure for the leading $\beta$ emitters is given in Fig. \ref{fig:beta-heating-nuclide-chart} and will be discussed later.

In order to better understand the role of the nuclei that give the leading alpha decay contributions in Fig. \ref{fig:isotope-heating-approach-ii} in the heating rates, let us analyze the decay chains of each of these nuclei. Since it was noticed earlier that the heating rates are not sensitive to the theoretical prescription for $\alpha$ decay rates, we shall just use the NMHF empirical formula (whenever data is not available) to evaluate $\dot\varepsilon_{\alpha}(t)$ and check for the sensitivity of the results to the different prescriptions for the $\beta$ decay rates. Note that the heating rates are evaluated using all available experimental data, and theoretical prescriptions are used only in the cases where data are not available. It should also be noted that the $\alpha$ decay rates appear explicitly in the calculation of the heating rates due to $\alpha$ decay in Equation (\ref{effectheatrate12}), but the dependence on the $\beta$ decay rates is through the network evolution used to find the abundance fraction $X_i(t)$ in (\ref{effectheatrate12}). {The abundance fraction is also affected by the model for the fission fragment distribution (FFD). Therefore, in the left and right panels of 
Fig. \ref{fig:isotope-heating-approach-ii}, we show the heating rates using the Panov and Mumpower model for fission respectively.} 

{{\it Panov model for FFD:}} The leading contributions to the heating rate from $\alpha$ emitters using the Tian and JINA Reaclib prescriptions for $\beta$ decay (in the network for abundance) come from $^{252}$Cf, $^{253}$Es, $^{254}$Es and $^{254}$Fm. The decay chains are short as can be seen below.
\[
^{252}\mathrm{Cf} \xrightarrow[2.65 \, {\rm y}] {\alpha}{}^{248}\mathrm{Cm} \xrightarrow[3.48 \times 10^{5} {\rm \, y}] {\alpha} \cdots 
\]
\[
^{253}\mathrm{Es} \xrightarrow[20.5 \, {\rm d}] {\alpha}{}^{249}\mathrm{Bk} \xrightarrow[327.2 {\rm \, d}] {\beta} ^{249}\mathrm{Cf} \xrightarrow [351 \,{\rm y}] {\alpha} \cdots 
\]
\[
^{254}\mathrm{Es} \xrightarrow[276 \, {\rm d}] {\alpha}{}^{250}\mathrm{Bk} \xrightarrow[3.2 {\rm \, h}] {\beta} ^{250}\mathrm{Cf} \xrightarrow [13.1 \,{\rm y}] {\alpha} \cdots 
\]
\[
^{254}\mathrm{Fm} \xrightarrow[3.24 \, {\rm h}] {\alpha}{}^{250}\mathrm{Cf} \xrightarrow[13.08 {\rm \, y}] {\alpha} ^{246}\mathrm{Cm} \xrightarrow [4757 \,{\rm y}] {\alpha} \cdots 
\]

{In contrast, the dominant contributors using the Zhou $\beta$ decay rates are $^{213}\mathrm{Po}$, $^{217}\mathrm{At}$, and $^{215}\mathrm{Po}$. 
The corresponding decay chains are:
\[{}^{215}\mathrm{Po} 
\xrightarrow [1.78 \, {\rm ms}] {\alpha} {}^{211}\mathrm{Pb} \xrightarrow [36.1 {\rm \, min}] {\beta^{-}} {}^{211}\mathrm{Bi}
\xrightarrow [2.14 \, {\rm min}] {\alpha} {}^{207}\mathrm{Tl} \xrightarrow [4.77 {\rm min}] {\beta^{-}} {}^{207}\mathrm{Pb} {\rm (stable)}\]
and
\[
{}^{217}\mathrm{At} \xrightarrow[32.6\,\mathrm{ms}]{\alpha}
{}^{213}\mathrm{Bi} \xrightarrow[45.6\,\mathrm{min}]{\beta^-}
{}^{213}\mathrm{Po} \xrightarrow[3.71\,\mu\mathrm{s}]{\alpha}
{}^{209}\mathrm{Pb} \xrightarrow[3.235\,\mathrm{h}]{\beta^-}
{}^{209}\mathrm{Bi}\;{\rm (stable)}\]
}
It should be noted that the nuclei involved in these sequences have relatively short half-lives and 
the decays of these two nuclei initiate a rapid cascade of subsequent decays that release a significant amount of energy over a short timescale.
{The energy release from the intermediate nucleus $^{213}\mathrm{Po}$ in the chain, closely follows the evolution of $^{217}\mathrm{At}$. 
$^{215}$Po and $^{217}$At could be originating from the decays of $^{223}$Ra and $^{225}$Ac as follows:
\[{}^{223}\mathrm{Ra} \xrightarrow[11.44 \, {\rm d}] {\alpha}{}^{219}\mathrm{Rn} \xrightarrow[3.96 {\rm \, s}] {\alpha} {}^{215}\mathrm{Po} \]
\[{}^{225}\mathrm{Ac} \xrightarrow[9.91\,\mathrm{d}]{\alpha}
{}^{221}\mathrm{Fr} \xrightarrow[4.8\,\mathrm{min}]{\alpha}
{}^{217}\mathrm{At} \]
The importance of $^{223}$Ra and $^{225}$Ac in kilonova heating was 
noticed by Wu et al. \cite{wu/2019}, Hotokezaka and Nakar \cite{hotokezaka/2020} (see references therein) and their role in the kilonova light curve between 10 and 25 days was later noted by Chen and Liang \cite{chen/2023}. More recently, 
Ref. \cite{liu/2025} also found the late time light curves to be sensitive to these two elements and constrained the pre-radioactive abundances of these elements produced in the merger associated with GRB 230307A to be at least on the order of 10$^{-5}$, consistent with \cite{chen/2023}.}
The above chains of $^{215}$Po and $^{217}$At are responsible for the changes observed from 10 to 100 days, by which time the heating rate decreases significantly (see Figure \ref{fig:isotope-heating-approach-ii}(c)). The decay chains of the dominant nuclei found using the Tian and JINA Reaclib rates do not lead to such cascades but are longer-lived and hence contribute even at large times.
The $\alpha$ decay rates are taken from experiment when available and from the NMHF empirical formula in the absence of data, in all three cases as before. Alpha decay dominates as compared to beta decay at large times in all cases. This enhanced contribution from $\alpha$ emitters arises from the combination of their relatively large decay energies and their efficient thermalization at late times.

{Mumpower model for FFD: The main contributors to the $\alpha$ decay heating rates remain the same as with the Panov model, using the Reaclib and Tian prescriptions for the $\beta$ decay rates. In the third case with the Zhou rates, the three main leading contributors are $^{213}$Po, $^{217}$At, and $^{221}$Fr, with $^{221}$Fr decaying to $^{217}$At with a lifetime of 4.8 min, as can be seen in the chain given above. Though there is no major change in the 
specific nuclei which contribute the most and the general result that the alpha decay contribution dominates at large times remains, the relative role of $\alpha$ and $\beta$ decay changes with different models of the FFD. 
The latter difference is due to a significant change in the leading $\beta$ decay emitters, to be discussed in the next subsection.}

\subsection{Leading $\beta^{-}$ emitters}

\begin{figure}[H]
    \centering
    \includegraphics[width=\textwidth]{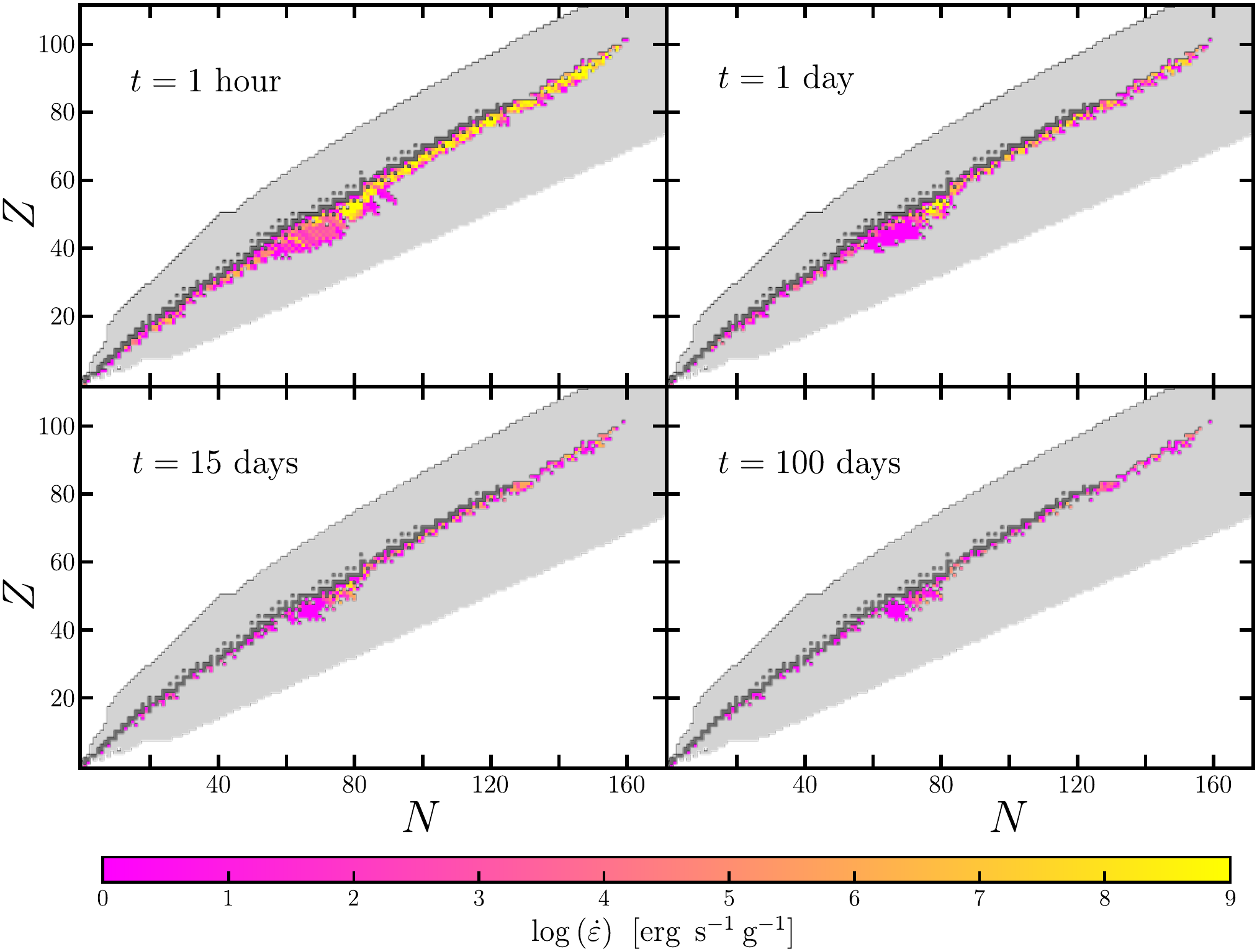}
    \caption{
    Evolution of the distribution of the $\beta$ effective heating rate contribution through the chart of nuclides, with decay rates taken from the Reaclib library {and the Panov model for the fission fragment distribution}. {Details of the WinNet calculation are provided in Sec.~\ref{sec:winnet_calculation}.} }
    \label{fig:beta-heating-nuclide-chart}
\end{figure}

\begin{figure}
    \centering
    \includegraphics[width=1\linewidth]{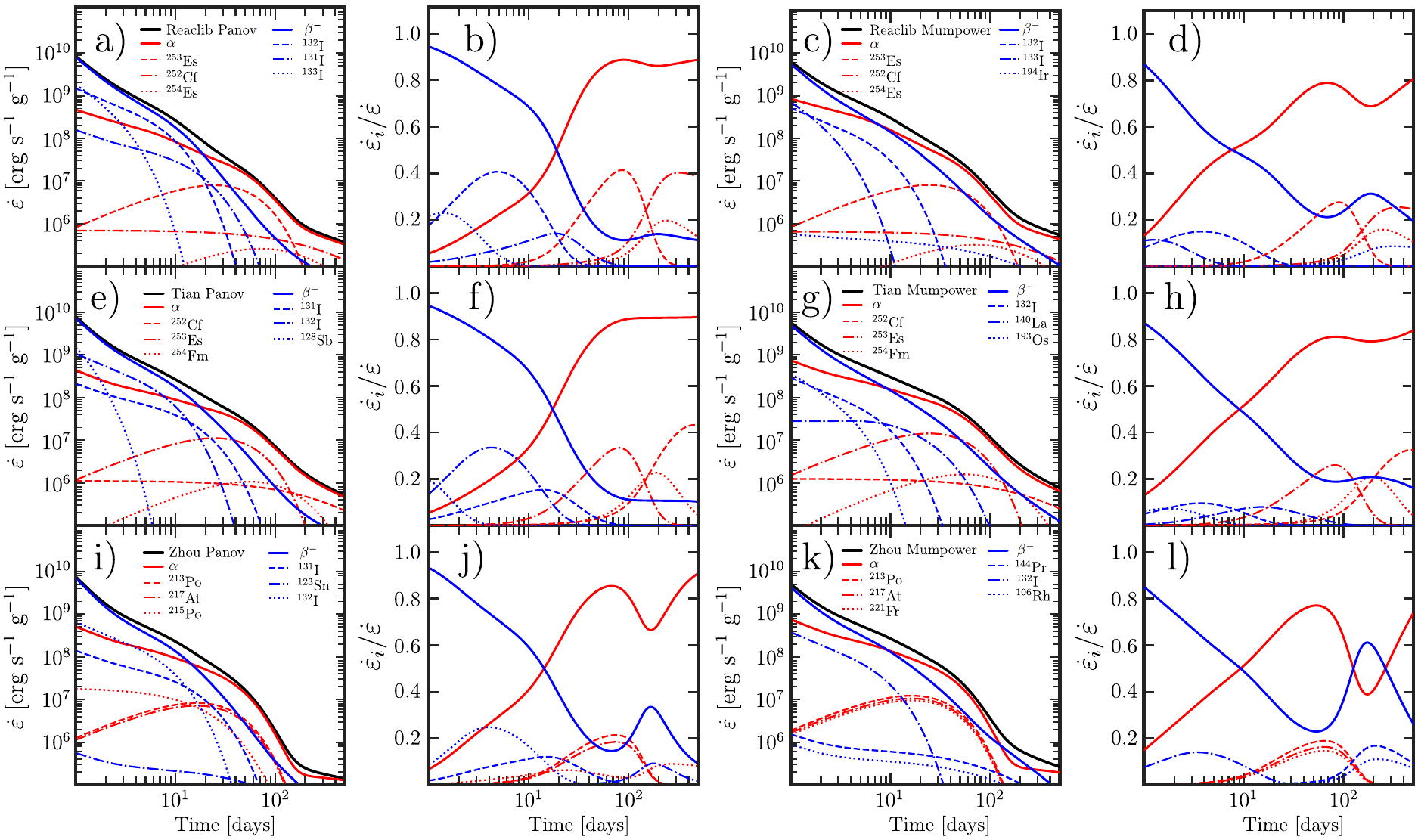}
    \caption{Effective heating rates (left panel) and fractional contribution of different isotopes (right panel). Black solid lines indicate the total effective heating rates $\dot\varepsilon(t) = \dot\varepsilon_{\alpha}(t) + \dot\varepsilon_{\beta}(t)$ using different prescriptions for the theoretical decay rates. Red and blue solid lines indicate the total effective heating rates $\dot\varepsilon_{\alpha}(t)$ and $\dot\varepsilon_{\beta}(t)$, respectively. Total rates are evaluated using all nuclei (see text). The dashed and dot-dashed lines indicate a few leading contributors, $\dot\varepsilon_{i}$. Figures from the first two columns correspond to Panov FFD, while the last two use Mumpower FFD.}
    \label{fig:isotope-heating-approach-ii}
\end{figure}

It can be seen in Fig. \ref{fig:isotope-heating-approach-ii} that {within the Panov model} isotopes of iodine seem to play an important role in contributing to the heating rate. 
A major contribution comes from $^{131,132,133}$I and $^{123}$Sn as well as $^{128}$Sb, depending on the prescription of the theoretical $\beta$ decay rates. These nuclei do not have long decay chains producing a cascade as in the case of some of the $\alpha$ emitters. Figure \ref{fig:beta-heating-nuclide-chart} shows the time evolution of the heating rate due to $\beta$ decay through the chart of nuclides.
{In order to test the sensitivity of the results to the use of a different model for the FFD, in the right panel of Fig. \ref{fig:isotope-heating-approach-ii}, the heating rates using the Mumpower FFD are displayed. Unlike the case of the $\alpha$ decay heating rates, we see a significant difference in the leading contributors to the $\beta$ decay heating rates. With the Reaclib prescription, we have a new candidate, $^{194}$Ir, with single-step transformations to stable isotopes: $^{194}$Ir $\rightarrow$ $^{194}$Pt (Reaclib), $^{140}$La $\rightarrow$ $^{140}$Ce and $^{193}$Os $\rightarrow$ $^{193}$Ir (Tian), and $^{106}$Rh $\rightarrow$ $^{106}$Pd (Zhou). $^{144}$Pr (Zhou) goes over by $\beta$ decay to the extremely long-lives $^{144}$Nd which decays to the stable $^{140}$Ce. It is interesting to note that with the exception of the heavy nuclei $^{193}$Ir and $^{194}$Os, all the others emerge in a decay chain initiated by nuclear fission. }

{The significant difference in the leading contributors using the Panov and the Mumpower FFD models can be attributed to the underlying frameworks of the two models, which dump bigger abundances in one region or another. 
Whereas the Panov model is based on a semi-empirical approach, the Mumpower model 
is based on a microscopic-macroscopic approach. We refer the reader to \cite{formicola_2019, eichler_impact_2016, eichler_role_2015} for details. 
}

\section{Impact of $\alpha$ and $\beta^{-}$ prescriptions across different initial thermodynamic trajectories}\label{sensitivity_traj}
{The authors in \cite{kullmann/2023} found the sensitivity of heating rates to nuclear physics inputs to be significantly higher when only a single trajectory was used. The sensitivity reduced in the
calculations performed with an ensemble of 150 to 300 trajectories. The nuclear 
uncertainties were found to strongly depend on the conditions adopted for the 
individual trajectories. In view of these findings, we assess 
the sensitivity of the heating rates to different $\alpha$- and
$\beta^{-}$-decay prescriptions across a representative sample of astrophysical
conditions, by generating an ensemble of 120 thermodynamic trajectories following
the parametric approach of \citet{kuske/2025}, hereafter KAR25.}

\subsection{Parametric Thermodynamic Trajectories}
\label{sec:trajectories}
{Each trajectory
is fully characterized by three physical parameters evaluated at an initial temperature $T_0 = 7\,\text{GK}$, which corresponds to the epoch at which nuclear statistical equilibrium (NSE) freezes out. The first parameter is the entropy per baryon $s_0$, the second is the initial electron fraction $Y_{e,0}$, and the last one is the expansion timescale $\tau$. The trajectories are drawn from a prior region representative of the cold, neutron-rich dynamical ejecta, with $Y_{e,0} \in [0.01,\,0.20]$, $s_0 \in [1,\,10]\,k_\text{B}\,\text{baryon}^{-1}$, and $\tau \in [0.2,\,2]\,\text{ms}$. Parameters are sampled using rejection sampling, with $Y_{e,0}$ drawn uniformly and $s_0$ and $\tau$ drawn log-uniformly within these bounds, until 120 trajectories pass a set of physical admissibility filters. The first terminal velocity implied by the density profile, $v \approx r_0/(3\tau)$ with $r_0 = 50\,\text{km}$ must not exceed $0.8\,c$; Also, the initial density must satisfy $\rho_0 < 10^{12}\,\text{g}\,\text{cm}^{-3}$, above which the Timmes EOS becomes inaccurate due to the omission of nuclear interactions; finally $\tau > 0.2\,\text{ms}$, below which hydrodynamic tracer ensembles do not contain resolved trajectories \citep{radice_dynamical_2016}.}
{
For each accepted set $(Y_{e,0},\,s_0,\,\tau)$, the initial density $\rho_0$ is determined self-consistently by iterating between the ion-dominated Sackur--Tetrode \cite{sackur_anwendung_1911, tetrode_chemische_1912}
entropy relation,
\begin{equation}
    \rho_0 = \exp\!\left(\tfrac{5}{2} - s_0\bar{A}\right)
    \frac{(2\pi m_u)^{3/2}(k_\text{B}T_0)^{3/2}\bar{A}^{5/2}}{N_\text{A}\,h^3},
    \label{eq:rho0_entropy}
\end{equation}
and a 47-isotope NSE solver \citep{timmes_accuracy_1999}, which provides the mean nucleon number $\bar{A}$ and mean proton number $\bar{Z}$ of the NSE composition at $(T_0,\,\rho_0,\,Y_{e,0})$. The iteration is initialized at $\rho_0 = 10^{10}\,\text{g}\,\text{cm}^{-3}$ and converges once $|\log_{10}\rho_0^{(k+1)} - \log_{10}\rho_0^{(k)}| < 10^{-3}$, which is typically achieved within four to six iterations.
The subsequent density evolution follows the two-branch profile of \citet{lippuner/2015} (their Eq. 1; also KAR25 Eq. 1),
\begin{equation}
    \rho(t) = \rho_0\,
    \begin{cases}
        \exp\!\left(-t/\tau\right) & t \leq 3\tau, \\[4pt]
        \left(\dfrac{3\tau}{e\,t}\right)^{\!3} & t > 3\tau,
    \end{cases}
    \label{eq:rho_lr15}
\end{equation}
which is $C^1$-continuous at $t = 3\tau$ by construction and transitions from an initial exponential decompression to a homologous free-expansion phase ($\rho \propto t^{-3}$) appropriate for the bulk of the merger ejecta.
The temperature history is derived within the code as described in section ~\ref{sec:heating}. 
Each trajectory is discretized on 300 logarithmically spaced time points over the interval $[2.5\times10^{-6},\,5.4\times10^{-3}]\,\text{s}$ and written as a \textsc{WinNet} input file \citep{reichert/2023} containing columns of time, temperature (in GK), density, radius, and the constant electron fraction $Y_{e,0}$.
}
{
The final ensemble of 120 trajectories spans the parameter ranges $Y_{e,0} \in [0.01,\,0.20]$, $s_0 \in [1,\,10]\,k_\text{B}\,\text{baryon}^{-1}$, and $\tau \in [0.2,\,2]\,\text{ms}$, consistent with the conditions identified for the tidal dynamical ejecta in neutron-star merger simulations (see KAR25 Table 3 and Fig.~7).
}

\subsection{Temperature Evolution and Nuclear Self-Heating}
\label{sec:heating}
{
As explained in section ~\ref{sec:winnet_calculation}, the reference trajectory is tabulated only out to $ 5.4\,\text{ms}$; therefore, the thermodynamic evolution after this time is calculated as an extrapolation including the self-heating using the Timmes EOS from \cite{timmes_accuracy_2000}. The procedure will be described below, and it is also implemented for our parametric trajectories described in Sec.~\ref{sec:trajectories}.
}
\subsubsection{Extrapolation beyond the tabulated trajectory}
{
Once the trajectory has ended, \textsc{WinNet} extrapolates the hydrodynamic quantities using the adiabatic prescription of \citet{korobkin/2012}. A residual expansion velocity is first obtained from a fit of the radius against time over the last $w$ points of the trajectory,
\begin{equation}
    v = \frac{\left(\sum_{i=N-w}^{N} r_i\right)\left(\sum_{i=N-w}^{N} t_i\right)
    - w\left(\sum_{i=N-w}^{N} r_i t_i\right)}
    {\left(\sum_{i=N-w}^{N} t_i\right)^{2}
    - w\left(\sum_{i=N-w}^{N} t_i^{2}\right)} ,
    \label{eq:residual_velocity}
\end{equation}
after which the radius continues ballistically as
$r(t) = r_N + v\,(t - t_N)$ and the density follows $\rho(t) = \rho_N\left[r_N/r(t)\right]^{3}$, asymptoting to
$\rho \propto t^{-3}$.
We emphasize that this extrapolation is continuous with our parametrization, for $\tau \leq 2\,\text{ms}$ the density profile of Eq.~\eqref{eq:rho_lr15} has already entered its homologous branch ($t > 3\tau$) well before $t_N$ ($t_N=5.4\, \text{ms}$), so the extrapolated law reproduces the same power-law decline.}

\subsubsection{Nuclear heating}
{
The thermodynamic evolution of the system takes into account self-heating due to nuclear processes since the algorithm used throughout the entire work evolves the \emph{entropy} as presented in \cite{freiburghaus_1999} and implemented in \textsc{WinNet}. The entropy per baryon is updated at each time step according to
\begin{equation}
    \Delta S = -\frac{1}{k_{\rm B}T}
    \sum_i \left(\mu_i + Z_i\,\mu_e\right)\Delta Y_i \; - \; \Delta q ,
    \label{eq:heating_mode1}
\end{equation}
where $\mu_i$ and $Z_i$ are the chemical potential and proton number of nucleus $i$, $\mu_e$ is the electron chemical potential, $\Delta Y_i$ is the change in abundance over the step, and $\Delta q$ is the energy radiated away from (or deposited into) the system by neutrinos within the same interval. The temperature is then recovered by inverting the Helmholtz equation of state of
\citet{timmes_accuracy_1999},
\begin{equation}
    T = T\!\left(\rho,\, S,\, Y_e,\, \{Y_i\}\right).
    \label{eq:eos_inversion}
\end{equation}
The previous procedure is applied for times within the trajectory, and after the trajectory, the temperature used accounts for the effect of changes in the abundance throughout the entire evolution. The chemical potentials entering Eq.~\eqref{eq:heating_mode1} are obtained from the nuclear masses and partition functions from the JINA REACLIB database for the ions, and from the tabulated Helmholtz values \citep{timmes_accuracy_2000} for $\mu_e$. Neutrino losses $\Delta q$ are evaluated from tabulated average neutrino energies released per $\beta$-decaying nucleus \citep{brown_endfb-viii0_2018}, supplemented by a global fraction $0.4$ where such data are unavailable. Because the heating scheme assumes that all neutrinos escape freely from the medium and therefore contribute purely as an energy sink, heating is activated only once the density falls below $10^{11}\,\text{g}\,\text{cm}^{-3}$, below which this assumption is justified.
}{The trajectories were then constructed only from $\rho(t)$, $Y_{e,0}$ and the initial entropy inherited from the parametrization. We have verified that the entropy reported by \textsc{WinNet} at the first time step reproduces the input value $s_0$ used to construct each trajectory, confirming that the initial state is thermodynamically consistent between the trajectory generator and the network.
Finally, all reaction rates are held fixed below $T= 10^{-2}\,\text{GK}$, the lower bound of the temperature range over which the REACLIB fits are valid \citep{cyburt/2010}. Since the late-time heating analysed in Sec.~\ref{rol_nucleai} is dominated by $\alpha$ and $\beta^{-}$ decays at essentially terrestrial conditions, for which the rates are temperature independent.
}
\subsection{Results across the thermodynamic trajectories}\label{sec:results}
\begin{figure}
    \centering
    \includegraphics[width=1\linewidth]{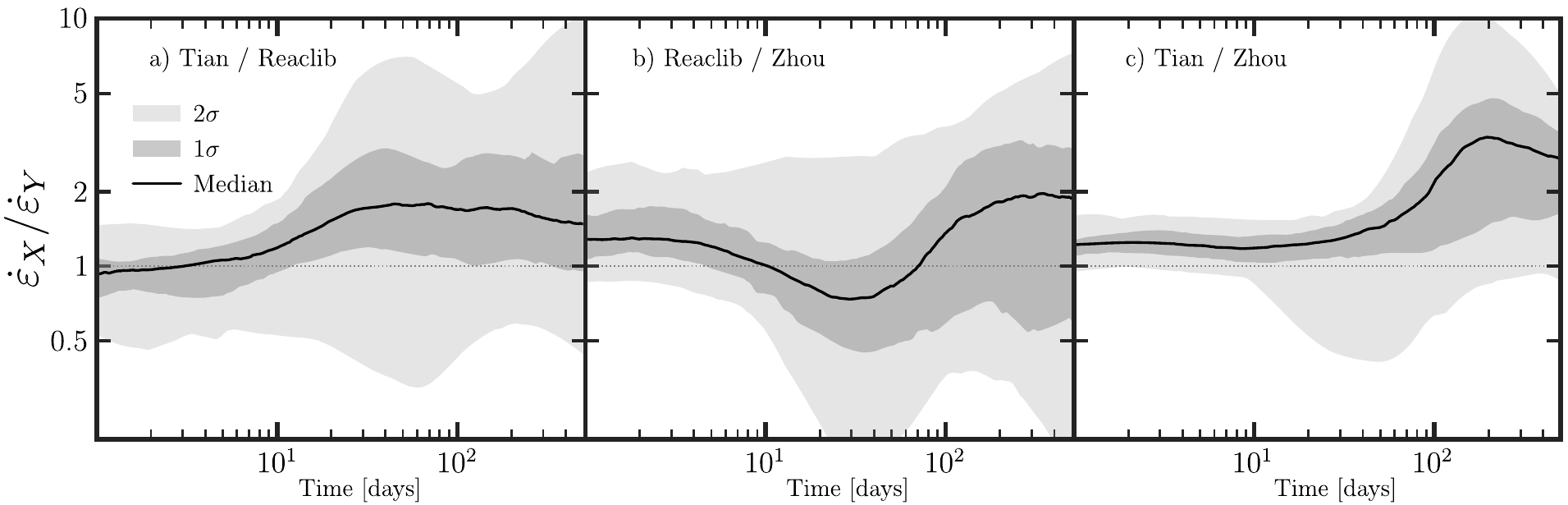}
    \caption{Ratio between prescriptions of the total heating rate using Panov FFD. Labels $X$ and $Y$ refer to the prescriptions: a) $X$ corresponds to Tian while $Y$ to Reaclib, and similarly for b) and c), as shown in the legends. The bands represent the distribution of all 120 trajectories, with the majority ($\sim$68\%) shown by the dark shaded region. The solid line gives the mean.}
    \label{fig:envelopes}
\end{figure}

\begin{figure}
    \centering
    \includegraphics[width=1\linewidth]{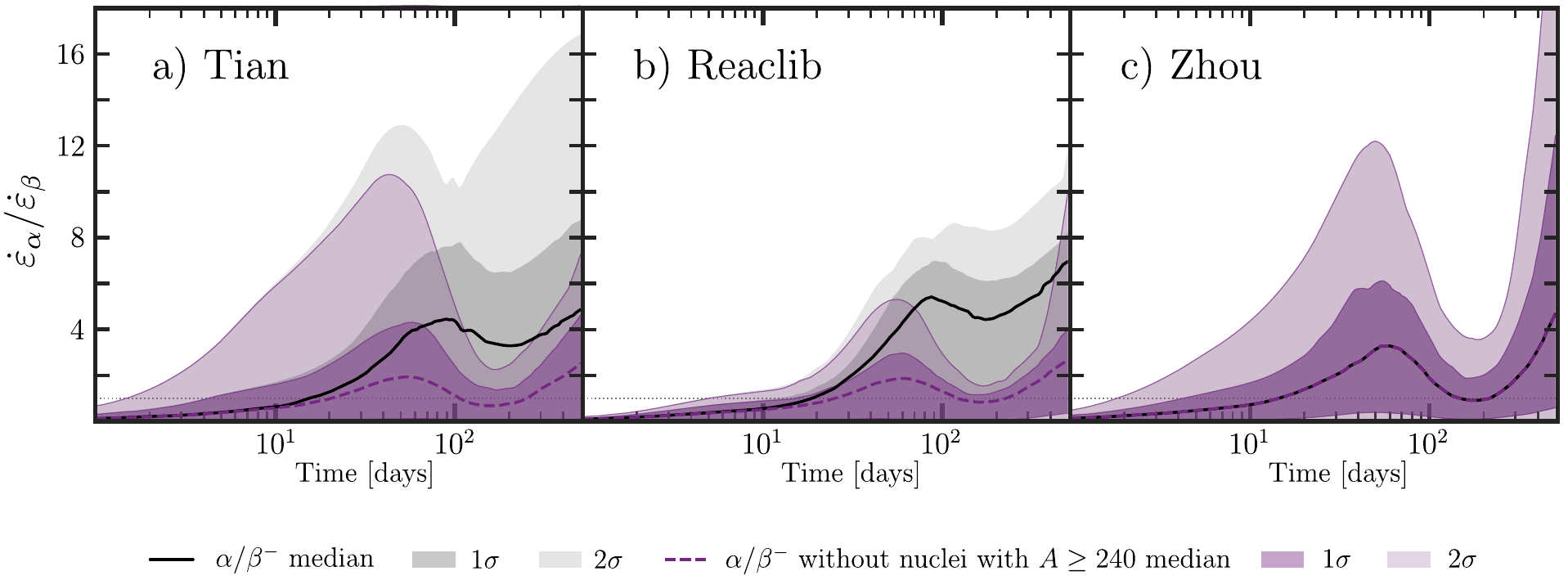}
    \caption{Ratios between the effective heating rate due to $\alpha$ decay ($\dot \varepsilon_{\alpha}$) and the effective heating rate due to $\beta^{-}$ decay ($\dot \varepsilon_{\beta^{-}}$) for each prescription. The gray bands represent the distribution of the 120 trajectories, with 68\% lying in the dark shaded region.
    The solid line shows the median curve. The colored bands represent the same but without the contribution of nuclei with $A\geq240$. }
    \label{fig:alpha_groups}
\end{figure}

{
In Fig. \ref{fig:envelopes} we present the total heating rate ratios between prescriptions. We see that for $t\sim1-3 \text{ days}$ all ratios behave similarly. All three medians lie within $\sim30\%$ of unity until about 10 days. This is expected since at those epochs heating is dominated by a broad ensemble of beta emitters whose rates are mostly experimentally known, so the theoretical prescription has little leverage. Beyond $t\sim30$ days, the ratios show a large divergence. $\dot\varepsilon_{Tian}$ is bigger than $\dot\varepsilon_{Zhou}$ by about a factor $3.0$ beyond 200 days, with the highest ratio reaching a factor $\sim 7$. At large times, the scatter between trajectories (the entire shaded region) increases significantly,  
exceeding the median offset.}
{
Regarding the channel dominance, our results show that alpha decay dominates for $\sim3/4$ of the trajectories and the onset depends on the prescription and the initial electron fraction ($Y_{e,0}$). In the $Y_{e,0} = 0.15-0.21$ bin, 
half of the $21$ runs performed, never reach alpha dominance out to $480$ days; below $Y_{e,0} = 0.10$ every single run does. This behavior is expected since alpha heating requires the trans lead material that only forms at low $Y_e$. 
As early as 3 days, the percentages of trajectories with $\alpha$ dominance are Tian = $14\%$, Zhou = $10\%$ vs Reaclib = $1\%$. This indicates that Tian and Zhou prescriptions make the alpha contribution relatively more important sooner. 
}{The origin of $\alpha$ dominance at late times is clarified in Fig. \ref{fig:alpha_groups}, which shows the ratios 
$\dot \varepsilon_\alpha/\dot \varepsilon_\beta$ across the trajectories (gray band, with the median as solid line). From that figure, we find high ratios indicating that the alpha heating rate dominates. Fig. \ref{fig:alpha-heating-nuclide-chart} identifies two distinct regions of the chart that dominate the $\alpha$ heating, $A\ge240$ and $208\le A\le230$. The leading contributors with Tian and Reaclib prescriptions lie in the first region, whereas those with Zhou lie in the second. The key difference between regions is that they behave differently in time (see Fig. \ref{fig:isotope-heating-approach-ii}): contributions from $A\ge240$ nuclei overlap over a broad region (though peaking at different times), producing a smooth curve, while the $208\le A\le230$ nuclei accumulate over a common timescale. Therefore, if nuclei from $A\ge240$ do not contribute, the smooth behavior is lost and we find a valley in the contribution. This is confirmed by the colored bands in Fig. \ref{fig:alpha_groups}, which repeat the calculation with all $A\ge 240$ removed. A valley then appears near $\sim200$ days consistently across prescriptions and trajectories.}

\begin{figure}
    \centering
    \includegraphics[width=0.9\linewidth]{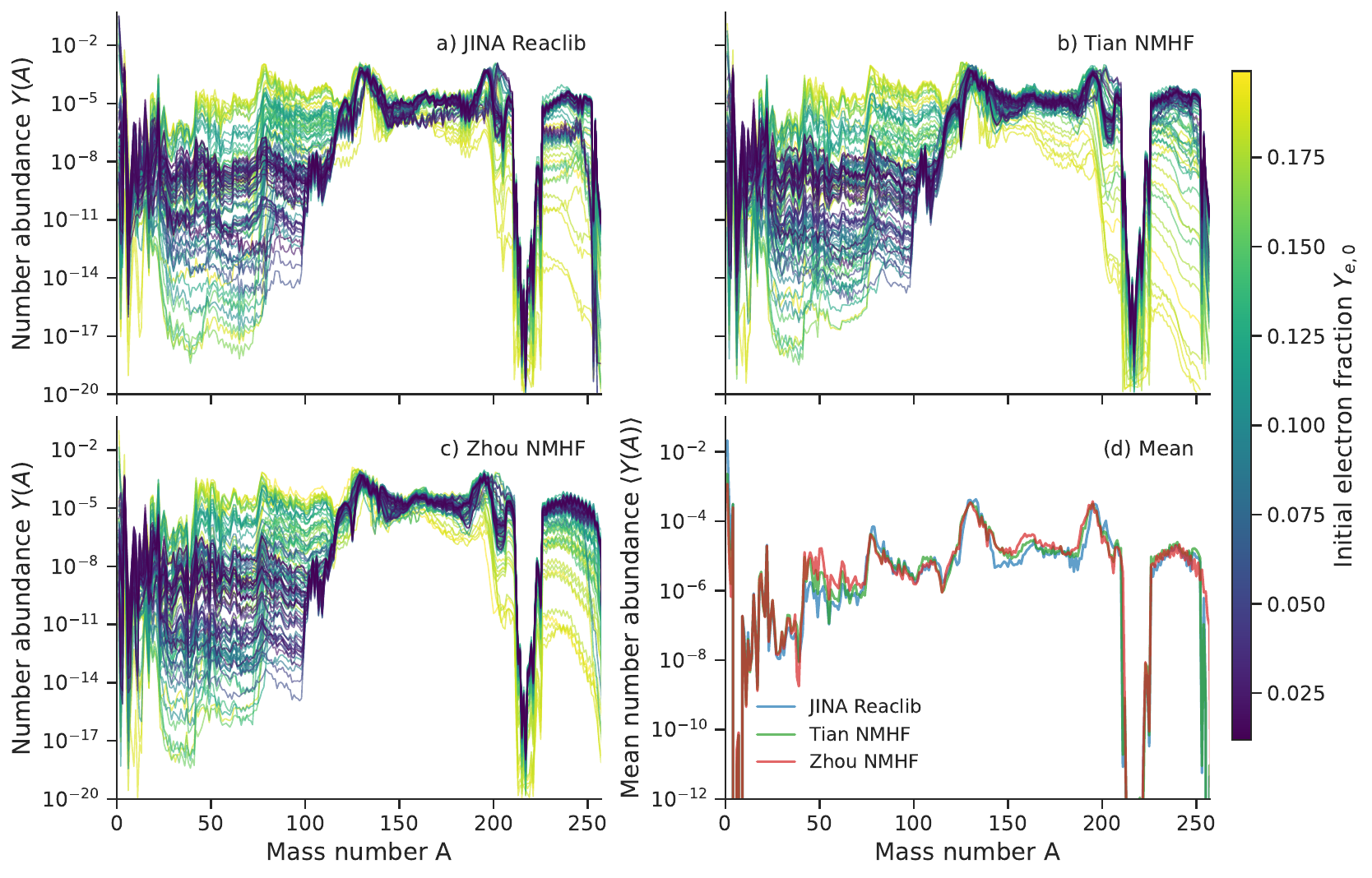}
    \caption{Abundance pattern at 500 days for the different prescriptions using Panov FFD. Figures a), b), and c) represent the results for calculations using Reaclib, Tian and Zhou, respectively. The color scale presents the initial electron fraction of the trajectory. Figure d) presents the mean value across trajectories of the abundance.}
    \label{fig:abundances_trajectories}
\end{figure}

{
  Even though the FFD used throughout the entire trajectory analysis is Panov, it is expected that the behavior described above holds for other FFDs since the changes in the abundance pattern (which controls the population of the relevant regions) are more drastically affected by the initial conditions of the trajectory than the selection of the FFD; see Fig. \ref{fig:abundances_trajectories}
}

\section{Kilonova light curves}\label{lightcurves}

As presented in Section \ref{rol_nucleai}, the heating rate may deviate from a typical power-law, leading to small fluctuations and changes in the slope of the light curve. It was also argued that these small features could be associated with the presence of certain species. At the same time, it was found (see Equation (\ref{lumn3})) that the luminosity has a direct dependence on the effective heating rate at late times. Therefore, any particular behavior of the effective heating rate at large times would be observable in the luminosity at late times. In this section, the impacts of these features on luminosity are presented and analyzed. 
We compute the luminosity as a function of time using Equations \eqref{lumin_t<tc} and \eqref{Luminosity(t)_our_work_t>tc}. For early times, from $t=1$ second to $t=t_c$, with $t_c=\sqrt{(2 \kappa M)/(\pi v c)}$, we apply Equation (\ref{lumin_t<tc}), while for later times, from $t=t_c$ to $t=500$ days, we use Eq. \ref{Luminosity(t)_our_work_t>tc}. {The calculations are done for a single trajectory as in most of the manuscript (conditions specified in section \ref{sec:winnet_calculation}) with}  
an ejecta velocity of $v=0.15c$, and a total ejecta mass of $M=0.05M_{\odot}$ as in \cite{li/1998}. {Results in Fig. \ref{fig:kilonova-luminosity}  are however presented for three different values of the opacities, namely, $\kappa =0.2 \, {\rm cm^{2}\, g^{-1}}$ (similar to the original work of LP), $\kappa =10 \, {\rm cm^{2}\, g^{-1}}$ and 
$\kappa = 100 \, {\rm cm^{2}\, g^{-1}}$. An electron fraction, $Y_e \le 0.25$ as chosen here for the single trajectory calculations, corresponds to tidal ejecta concentrated along the equatorial plane and produces lanthanides and actinides by $r$-process, leading to high opacities \cite{tanaka/2020}. Higher $Y_e$ values suppress the synthesis of lanthanides and actinides, and the ejecta retains low opacity, powering the kilonova at early times ($\sim$ hours).  
\begin{figure}[h]
    \centering
    \includegraphics[width=1\textwidth]{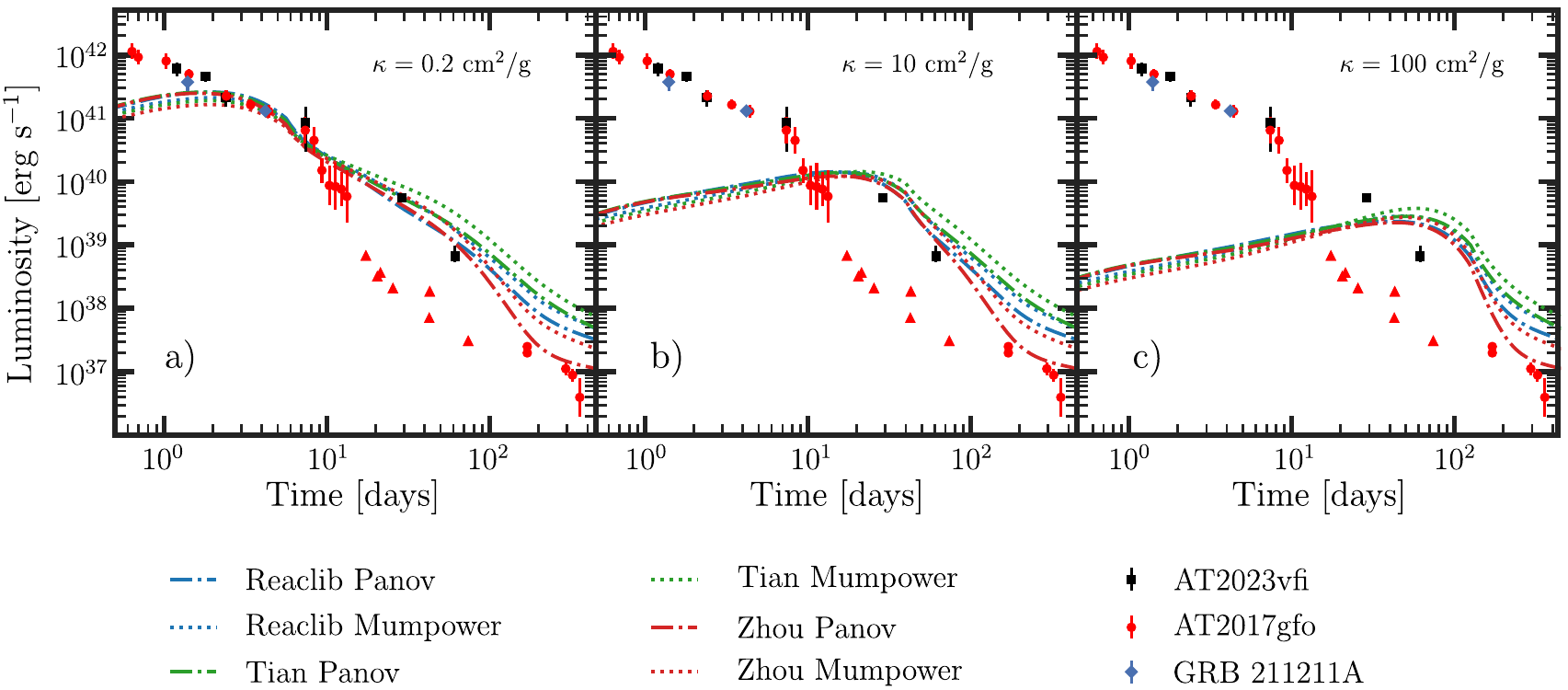}
    \caption{Luminosity as a function of time, using different values of the opacity, $\kappa$, and the total contribution to heating from $\alpha$ and $\beta^-$ decays. The different curves correspond to different prescriptions of the theoretical $\beta$ decay rates and FFD. The first label in the legend indicates the choice of $\beta$ decay rate; the second label indicates the particular choice of fission fragment distribution in the network, Panov \cite{panov/2001}, or Mumpower \cite{mumpower/2020}. {The red dots represent the reconstructed bolometric luminosity of the kilonova AT2017gfo, with the triangles indicating lower limits for the same kilonova \cite{wu/2019, tanvir/2017, villar/2018, kasliwal/2022}. The squares correspond to the kilonova AT2023vfi \cite{liu/2025}, and the diamonds to the kilonova associated with GRB 211211A \cite{yang/2024}.}}
    \label{fig:kilonova-luminosity}
\end{figure}
Fig. \ref{fig:kilonova-luminosity} with different values of opacities seems consistent with these expectations.
A commonly used analytic form \cite{zhai/2026} connecting the opacity and electron fraction was given in \cite{wumnras/2022} as: 
$$\kappa = 1 + {9 \over 1 + (4Y_e)^{12} }\,.$$
Given our choice of $Y_e$ = 0.0348 from WinNet, this corresponds to $\kappa =10 \, {\rm cm^{2}\, g^{-1}}$, which will be used in the next figure to study the effect of the main contributors to the heating rates. A more realistic opacity scheme which does not just rely on $Y_e$ can be found in \cite{magistrelli/2026}.}

Figure \ref{fig:kilonova-luminosity}
shows the bolometric luminosity obtained using different prescriptions of the $\beta$ decay rates in the evaluation of the heating rates (green and red lines). The $\alpha$ decay rate is taken to be NMHF \cite{sharma/2021} in all cases since the heating rates were found to be insensitive to the $\alpha$ decay rate prescription. In addition, we use two different prescriptions for the fission fragment distributions in the network while performing the evolution to obtain abundances (used in the evaluation of heating rates). This figure also displays the luminosities obtained using all decay rates from JINA Reaclib (blue curves). These calculations are compared with observed luminosities of the kilonovae AT2017gfo and AT2023vfi. The contribution to heating comes from $\alpha$ and $\beta^-$ decays only. 
Around a few days after the merger {and with $\kappa=0.2\, {\rm cm^{2}\, g^{-1}}$}, the models converge to luminosities of order $\sim10^{41} -10^{42}\,{\rm erg\,s^{-1}}$, reproducing the typical peak luminosity of observed kilonovae. 
{Higher values of $\kappa$ produce much smaller luminosities at early times.}
We do not expect good agreement with data at small times since we are not taking into account mechanisms of heat production other than $\alpha$ and $\beta^-$ decay. 

At intermediate times ($\sim 2–10\text{ days}$), the luminosity evolution closely follows the behavior expected from radioactive heating. All calculations produce a similar slope in this regime, reflecting the approximate power-law decay of the heating rate arising from the combined contribution of many radioactive nuclei. In this time interval, the differences between the adopted decay-rate prescriptions remain small, indicating that the statistical averaging over many decay channels still governs the heating. Significant differences between different prescriptions of decay rates emerge at later times ($t\geq20\text{ days}$). In this regime, the luminosity curves begin to diverge by up to an order of magnitude depending on the adopted decay rate prescription. In particular, calculations using the Tian $\beta^{-}$-decay rates tend to produce higher late-time luminosities, while those based on the Zhou prescription show a faster decline. These differences reflect the transition to a regime where the heating becomes dominated by the decay of a few nuclear species rather than by a statistical ensemble. 

{The figure also highlights that the impact of the decay-rate prescriptions is more pronounced than the differences associated with the two fission-fragment distributions used in the simulations for abundances. Although the Panov \cite{panov/2001} and Mumpower \cite{mumpower/2020} fragment distributions introduce some variation, the dominant source of uncertainty in the late-time luminosity arises from the $\beta^{-}$-decay prescriptions that determine the abundance flow toward specific long-lived nuclei.} Overall, the comparison with observational data suggests that several models reproduce the luminosity evolution of AT2017gfo and AT2023vfi within uncertainties at early and intermediate times, while the late-time divergence between models reflects the sensitivity of kilonova emission to poorly constrained nuclear decay properties. This reinforces the idea that late-time kilonova observations provide a promising source of information.
\begin{figure}[H]
    \centering
    \includegraphics[width=0.85\linewidth]{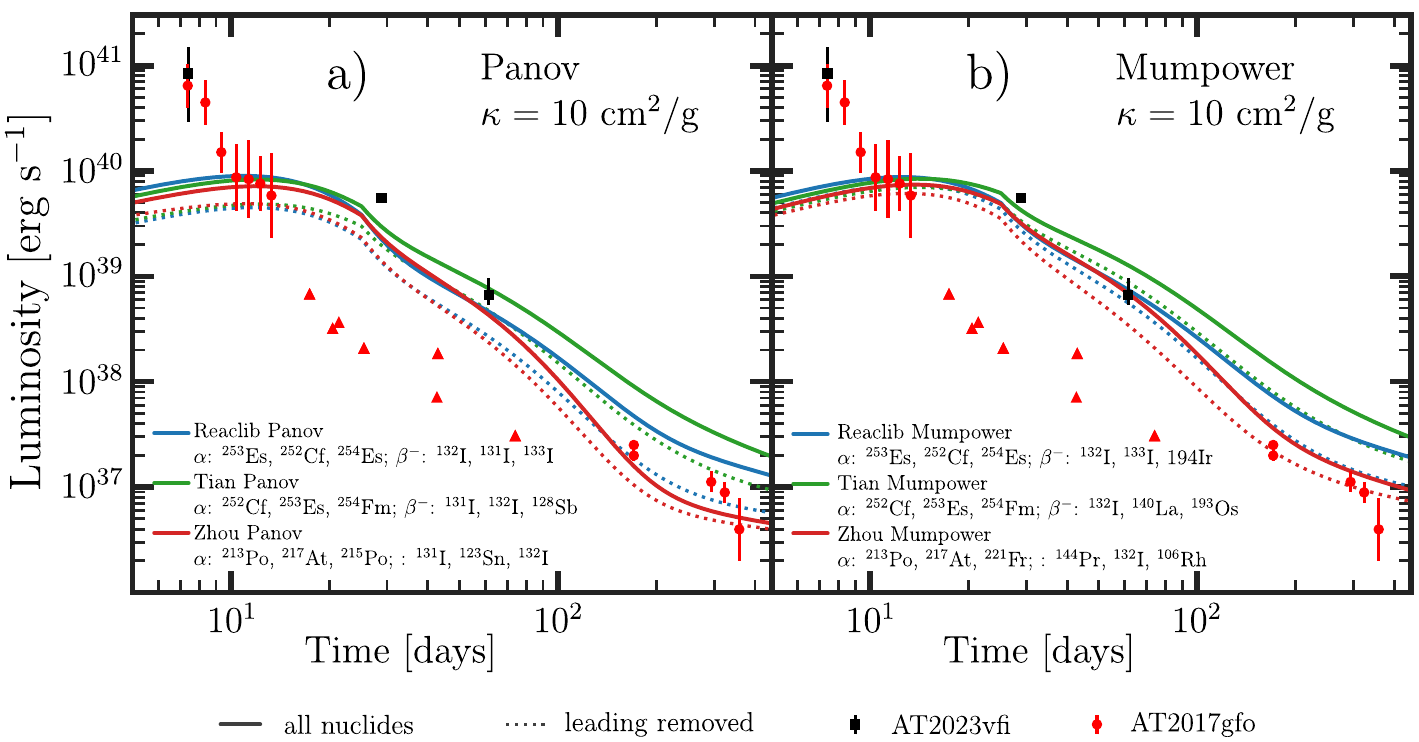}
    \caption{Luminosity curves as in Fig. \ref{fig:kilonova-luminosity} for different prescriptions of the $\beta$ decay rates and (a) Panov and (b) Mumpower FFDs. Solid lines indicate the luminosities powered by the total $\alpha$ and $\beta$ decay heating in each prescription. The dotted lines display the luminosity without the contribution of three leading $\alpha$ and three leading $\beta$ contributors shown in the legends. Data shown by the symbols are the same as in Fig. \ref{fig:kilonova-luminosity}. }
    \label{fig:impactluminosity}
\end{figure}

{Fig. \ref{fig:impactluminosity} allows us to understand the role of the dominant contributors to $\alpha$ and $\beta$ decay related heating in the luminosity curve. The dotted curves indicate the luminosities evaluated by ``switching off" the contribution of three $\alpha$ and three $\beta$ leading contributors for different prescriptions of the beta decay rates and FFDs.    
The collective effect of removing the six leading contributions does not change the shape of the curves except in the case of the Zhou rates. It is important to note that though the six nuclides listed in each case are the biggest contributors, there are several others with a large contribution, as can be seen in Figs \ref{fig:alpha-heating-nuclide-chart} and \ref{fig:beta-heating-nuclide-chart}. Separating out a particular set of nuclei which lead to the bumps in luminosity is therefore not trivial.}

\section{Summary}\label{summary}
Analytical and semi-analytical models in the literature were reviewed to obtain a physical insight into the contribution of the $\alpha$ and $\beta^-$ decay modes to the kilonova light curves. A modified version of the model from the pioneering work of Li and Paczy\'nski (MLP) was presented in order to study the heating rates from $\alpha$ and $\beta^-$ decays and their contribution to the luminosity at early and late times. The main modifications involved using (i) a discretized model for the heating rate (instead of the power law) with data on available and relevant $\alpha$ and $\beta^-$ decays, (ii) inclusion of the thermalization efficiency, and (iii) obtaining separate expressions for the luminosity at early and late times. Comparing with other analytical and semi-analytical expressions in the literature, it was gratifying to note certain similarities between the MLP model and much more recent ones in the literature. In the absence of decay rate data in some regions, heating rates were evaluated using theoretical prescriptions for the decay rates. The luminosity curves are found to be sensitive at late times to the decay rates used. The role of specific nuclei in heat generation and consequently in shaping the light curves was highlighted. 

The main findings of this work can be summarized as follows:
\begin{itemize}
    \item[(i)] Performing a discrete summation over all decays for the heating rate $\dot{\varepsilon}(t)$ as a function of time leads to deviations in the heating rates from the commonly used power-law behavior at large times.
    \item[(ii)] Characteristic shapes of the heating rates involving small bumps and the relative importance of $\alpha$ and $\beta^-$ decay are decided by {a set of} specific nuclei. Leading $\alpha$ and $ \ beta^-$-emitting contributors to heating rates are identified for a particular choice of initial conditions. 
    \item[(iii)] Using different prescriptions of the theoretical decay rates, $\alpha$ decay is found to give the dominant contribution at late times. $\beta^-$ decay dominates until about 10 days, after which $\alpha$ decay takes over and can contribute by two or more orders of magnitude higher to the heating rate. 
    \item[(iv)] Heating rates and hence the luminosity are found to be sensitive to the prescription of the theoretical $\beta$ decay rates at late times. The difference using different prescriptions can be up to two orders of magnitude by about 30-40 days. 
    \item[(v)] {The sensitivity of the above results on the heating rates to the variation of initial thermodynamical conditions 
    is tested by performing calculations for an ensemble of 120 trajectories. 
    Different prescriptions of the theoretical $\beta$ decay rates can give significantly different results at late times (after about 30-40 days). However, the general conclusion of $\alpha$ decay dominating at large times found within a single trajectory calculation still holds, mostly due to the $A \ge 240$ region playing a major role in this dominance. The latter result, though somewhat surprising given the complicated interplay between different factors which determine (see Fig. \ref{fig:DAG_dependencies}) the heating rates, is also gratifying and gives some confidence to results often obtained with single trajectories.} 
\end{itemize}
Given the sensitivity of the results to the theoretical prescriptions of the decay rates, we emphasize the need for obtaining more data in the relevant region of $\alpha$ and $\beta$ decays. Future late-time infrared observations of kilonovae, particularly with instruments such as JWST, may therefore provide direct constraints on poorly known r-process decay properties, effectively transforming kilonovae into macroscopic laboratories for nuclear physics far from stability. 
\begin{acknowledgments}
N.G.K. thanks the Faculty of Science, Universidad de Los Andes, Colombia, for financial support through Grant No. INV-2026-244-4229. RVL was supported by INCT-FNA (Instituto Nacional de Ci\^encia e Tecnologia, F\'{\i}sica Nuclear e Aplica\c c\~oes), research Project No.~464898/2014-5, and acknowledges support from CAPES/FAPERJ/CNPq. O.L.C. acknowledges support from the Natural Sciences and
Engineering Research Council of Canada (NSERC), from CFI JELF, and from the Ontario Research Fund – Research Infrastructure (ORF-RI), Small Infrastructure Fund (SIF).
\end{acknowledgments}

\bibliography{references}
\end{document}